\documentclass[12pt]{article} 
\usepackage{amsfonts}
\usepackage{amsmath}
\usepackage{amssymb}
\usepackage{array}
\usepackage{bigints}
\usepackage{booktabs}
\usepackage[nosort]{cite}
\usepackage{comment}
\usepackage{caption}
\usepackage{color}
\usepackage{dsfont}
\usepackage{float}
\usepackage{framed}
\usepackage{graphicx}
\usepackage{pgfplots}
\pgfplotsset{compat=1.16}
\usepackage{indentfirst}
\usepackage{mathrsfs}
\usepackage{multirow}
\usepackage{setspace}
\usepackage{subdepth}
\usepackage{subfig}
\usepackage{titlesec}
\usepackage[dotinlabels]{titletoc}
\usepackage{wrapfig}
\usepackage[all]{xy}
\usepackage{young}
\usepackage{slashed}
\usepackage[vcentermath]{youngtab}
\usepackage{pgfplots}
\pgfplotsset{compat=1.15}

\usepackage{hyperref}
\hypersetup{colorlinks=true}
\hypersetup{linkcolor=black}
\hypersetup{citecolor=red}
\hypersetup{urlcolor=blue}

\numberwithin{equation}{section}

\usepackage[left=2.5cm,right=2.5cm,top=2.5cm,bottom=3cm]{geometry}
\newcommand{\be}{\begin{equation}}
\newcommand{\ee}{\end{equation}}
\newcommand{\bea}{\begin{eqnarray}}
\newcommand{\eea}{\end{eqnarray}}
\def\la{\label}
\def\nref#1{(\ref{#1})}
\def\half{{1 \over 2 }}

\def\tilde{\widetilde}

\def\bar{\overline}
\def\b{\bar}
\def\d{\partial}

\def\ep{\varepsilon}
\def\1{{\mathds 1}}

\DeclareMathOperator{\tr}{\mathrm{tr}}

\newcommand{\Z}{{\mathbb Z}}

\newcommand{\R}{{\mathbb R}}

\def\CA{{\mathcal A}}

\def\CC{{\mathcal C}}

\def\CE{{\mathcal E}}
\def\CF{{\mathcal F}}

\def\CO{{\mathcal O}}

\def\CT{{\mathcal T}}

\def\CV{{\mathcal V}}

\DeclareFontShape{OT1}{cmr}{mx}{n}%
    {<->cmr10}{}
\newcommand{\mytitlefont}{\fontseries{mx}\selectfont}
\DeclareMathAlphabet{\titlemath}{OT1}{cmr}{mx}{n}

\begin{document}

\begin{titlepage}

\begin{center}

~\\[10pt]

{\fontsize{26pt}{0pt} \mytitlefont   Chern-Simons QED$_3$ and QCD$_3$}\\[8pt]
{\fontsize{26pt}{0pt} \mytitlefont in a Magnetic Field} 

\vskip25pt

Thomas T.~Dumitrescu$^1$ and Juan Maldacena$^2$

\vskip10pt

$^1$
{\it Mani L.\,Bhaumik Institute for Theoretical Physics,\\[-2pt] \it Department of Physics and Astronomy,}\\[-2pt]
       {\it University of California, Los Angeles, CA 90095, USA}\\[6pt]
       
$^2$
{\it Institute for Advanced Study,  Princeton, NJ 08540, USA }

\bigskip

\end{center}

\noindent  In this note, we consider two infinite families of three-dimensional quantum field theories in the presence of suitably large magnetic fields, which render their dynamics tractable.

First we discuss QED$_3$ with Chern-Simons level~$k \in \Z + N_f/2$ and~$N_f$ massless Dirac flavors in a magnetic field for the dynamical~$U(1)$ gauge group. The Gauss law implies that the filling of the Landau levels is determined by~$k$ and~$N_f$. If~$|k| < N_f/2$, the dynamics of the lowest Landau level gives rise to a uniform ground state that spontaneously breaks the~$SU(N_f)$ flavor symmetry and also exhibits a massless photon. Fully filled Landau levels lead to a uniform state with unbroken~$SU(N_f)$ and a massless photon; for a partially filled higher Landau level, we find that the analogous uniform, flavor-polarized state is unstable.

We then consider QCD$_3$ with gauge group~$SU(N_c)$, an even number~$N_f$ of massless fundamental Dirac flavors and no Chern-Simons term, in a background magnetic field for the baryon number global symmetry, $U(1)_B \subset U(N_f)$. In this case, we find several candidate vacua at leading order. This degeneracy is lifted at the next order, leaving as the true vacuum a state that spontaneously breaks~$U(N_f) \to U(N_f/2) \times U(N_f/2)$, the pattern argued for by Vafa and Witten in the theory without a magnetic field.
\vfill

\end{titlepage}

\tableofcontents

  \section{Introduction }

In this paper we continue our exploration of the phenomenon broadly referred to as magnetic catalysis~\cite{Klimenko,Gusynin:1994re,Gusynin:1995nb,Semenoff:1999xv} (see~\cite{Shovkovy:2012zn,Miransky:2015ava} for reviews), in the context of 2+1 dimensional gauge theories with fermions. In~\cite{Dumitrescu:2025vfp} we considered parity- and time-reversal-symmetric QED$_3$ without a Chern-Simons term. Here we consider two generalizations: First, we analyze QED$_3$ with a level-$k$ Chern-Simons term and $N_f$ Dirac flavors in a magnetic field for the dynamical~$U(1)$ gauge group. Earlier discussions of this theory in a magnetic field include~\cite{Hosotani:1993dg,Hosotani:1994sc,Itoh:1995zr,Kanemura:1996yd,Itoh:1998xk,Itoh:1998pi}, as well as~\cite{Cuomo:2021qws} in the limit of infinite gauge coupling. Second, we consider QCD$_3$ with $N_c$ colors and an even number~$N_f$ of fundamental Dirac flavors and no Chern-Simons term, which preserves parity and time-reversal; we study this theory in a background magnetic field for the global~$U(1)$ baryon symmetry.

Our main motivation is that these are very simple cases to study the magnetic catalysis phenomenon, which we find interesting due to the existence of very low energy fermions interacting with massless gauge fields.
As in~\cite{Dumitrescu:2025vfp}, this problem is solvable in the regime of strong magnetic field. The strong magnetic field introduces a scale $\sqrt{B}$, at which the gauge coupling is weak, $e^2 \ll \sqrt B$ or~$g^2 \ll \sqrt B$, for QED$_3$ and QCD$_3$, respectively. Integrating out the higher Landau levels, we can consider a theory at lower energies that includes the gauge bosons and the lowest Landau level fermions, which have zero energy before we couple them to the propagating gauge bosons. Integrating out the higher energy gauge bosons leads to an interaction between the fermions in the lowest Landau level. This interaction is relatively simple and frustration free, i.e.~it is a sum of positive terms that can be minimized simultaneously. This means that we can find the ground states of the leading four fermion Hamiltonian exactly. They are simple product states, as in quantum Hall ferromagnets~\cite{PhysRevB.30.5655,sondhi1993skyrmions,girvin1999quantumhalleffectnovel}, whose precise form depends on the system we are discussing.

\paragraph{For the QED$_3$ case,} we find that the Chern-Simons level contribution to the Gauss law determines how many Landau levels are filled: relative to the state with empty zero modes, $N_f/2 - k$ states are filled per flux quantum. There are three qualitatively different cases. First, if~$|k| < N_f/2$, the lowest Landau level is partially filled. In that case, we find states with spontaneously broken $SU(N_f)$ symmetry, with the breaking pattern~$SU(N_f) \to S\big(U(N_f/2 - k) \times U(N_f/2 + k)\big)$, and Nambu-Goldstone bosons (NGBs) with a quadratic dispersion relation, as in~\cite{Dumitrescu:2025vfp} for~$k = 0$. Second, we can completely fill the lowest or any other Landau level; then we have an unbroken $SU(N_f)$ symmetry and the fermions are gapped. In both cases, we have a massless photon, even though~$k \neq 0$, because the Hall response of the filled levels cancels the Chern-Simons term at long distances (see also~\cite{Hosotani:1993dg,Cuomo:2021qws}). The third possibility is that we partially fill a higher Landau level. In that case we find  that the uniform, flavor-polarized state is an exact eigenstate of the leading four fermion interaction, but that it is unstable: there are negative energy excitations, because the fermions in a higher Landau level carry magnetic moments that attract each other. We have not understood what the proper ground state is, but it may well violate translation symmetry, e.g.~as in~\cite{Koulakov:1996zz,Moessner:1996zz}.

\paragraph{For the QCD$_3$ case,} with the external magnetic field for the baryon symmetry, we find that the leading four fermion interaction has exact zero-energy states, in which~$L = 0, \ldots, N_f$ of the flavors completely fill the lowest Landau level. These states are annihilated by the color density, and they are degenerate at leading order. Higher order corrections lift the degeneracy at order~$g^4 \sqrt B$, through a three-loop diagram that we compute, and the lowest energy state is the half-filled lowest Landau level, $L = N_f/2$. This is the state that is invariant under~$\CC\CT$, combined with a flavor rotation, and it breaks the~$SU(N_f)$ symmetry to~$S\big(U(N_f/2) \times U(N_f/2)\big)$. This is the symmetry breaking pattern that Vafa and Witten proposed for the theory without a magnetic field~\cite{Vafa:1983tf,Vafa:1984xh,Vafa:1984xg}, and their argument continues to apply in a magnetic field.\footnote{~The vacua with~$L \neq N_f/2$ are reminiscent of those uncovered in~\cite{Armoni:2019lgb}, though the discussion there was limited to the large $N_c$ limit of 't Hooft.} The resulting Nambu-Goldstone bosons are described by a sigma model whose target space is a Grassmannian. We determine its leading terms, and we explain how its Berry term matches the anomaly in the continuous translation symmetry~\cite{Seiberg:2024wgj,Seiberg:2024yig} that is present in a magnetic field. In this sigma model the baryons are skyrmions.

\bigskip

\noindent In the remainder of this paper, we elaborate on these results. In section~\ref{mcssec}, we analyze QED$_3$ with a Chern-Simons term in a strong magnetic field: we derive the consequences of the Gauss law, and we discuss in turn the cases of partially filled zero modes, completely filled levels, and a partially filled higher level. In section~\ref{qcdsec}, we analyze QCD$_3$ in a magnetic field for baryon number: we find the zero-energy states of the leading interaction, determine which of them has the lowest energy, and discuss its excitations and the sigma model that describes them at low energies. Appendix~\ref{mcsapp} contains the charge density and current of a higher Landau level, which we use in section~\ref{mcssecpartial}, and appendix~\ref{BarEn} contains the energies of baryons for~$N_c = 2$.

\section{Adding a Chern-Simons Term to QED$_3$ in a Strong Magnetic Field}\label{mcssec}

In this section, we generalize the analysis of~\cite{Dumitrescu:2025vfp} to~$U(1)_k$ Maxwell-Chern-Simons theory with~$N_f$ massless Dirac fermions of unit charge. Throughout, we hold fixed the number of flavors~$N_f$, the Chern-Simons level~$k$ and the Maxwell gauge coupling~$e^2 \neq 0$, and we take the magnetic field~$B$ to be sufficiently strong, $e^2 \ll \sqrt B$ (see below for more detail). All our calculations turn out to be weakly coupled in this regime, organized as an expansion in the small parameter~$e^2/\sqrt B$. We show that the Gauss law fixes the filling of the Landau levels, and that for weakly-coupled fermions the Hall response of the filled states cancels the Chern-Simons term at long distances whenever the state is flavor polarized. (By this we mean that every flavor fills its individual Landau levels completely or not at all, see section~\ref{mcssecgauss} for more detail). In such a scenario, the photon remains massless, spontaneously breaking~$U(1)_m$, and charges are logarithmically confined. If~$|k| < N_f/2$, the exact solution of~\cite{Dumitrescu:2025vfp} extends with small changes, leading to precisely such a scenario (section~\ref{mcsseczero}). If~$|k| = N_f (n + \half)$ with~$n \geq 0$, completely filled Landau levels lead to gapped fermions and a weakly coupled massless photon NGB (section~\ref{mcssecfilled}). By contrast, in a partially filled higher Landau level, with~$n \geq 1$, an attraction between the magnetic moments of the fermions (relative to their Coulomb repulsion) destabilizes uniform flavor-polarized states; there we do not know the true ground state (section~\ref{mcssecpartial}). 

\subsection{Lagrangian, Symmetries, and the Magnetic Field}\label{mcssecsetup}

We follow the conventions of~\cite{Dumitrescu:2025vfp}. The theory contains~$N_f$ massless two-component Dirac fermions~$\Psi^i$ of unit charge, with flavor index~$i = 1, \ldots, N_f$, coupled to a dynamical~$U(1)$ gauge field~$a_\mu$, with an arbitrary bare Chern-Simons level~$k_\text{bare} \in \Z$,
\be\label{mcsaction}
S_\text{MCS} = \int d^3 x \, \left\{ - {1 \over 4 e^2} f_{\mu\nu} f^{\mu\nu} - i \b \Psi_i \gamma^\mu (\d_\mu - i a_\mu) \Psi^i + {k_\text{bare} \over 4\pi} \ep^{\mu\nu\rho} a_\mu \d_\nu a_\rho \right\}~.
\ee
We define the renormalized, physical Chern-Simons level via
\begin{equation}\label{kphys}
    k \equiv k_\text{bare} + N_f/2 \in \Z + N_f/2~.
\end{equation}
We work in a scheme in which every massless flavor contributes~$+\half$ to~$k$, see equation~(2.17) of~\cite{Dumitrescu:2025vfp}; there~$N_f$ was even and~$k_\text{bare} = - N_f/2$, so that~$k = 0$ and the theory had time-reversal.

For every~$k$ in~\eqref{kphys}, the theory has an~$SU(N_f)$ flavor symmetry,\footnote{~Globally, the continuous zero-form symmetry is given by the quotient~$(SU(N_f) \times U(1)_m) / \Z_{N_f}$, generated by~$(e^{2 \pi i/N_f}, e^{2 \pi i k_\text{bare}/N_f})$, see~\cite{Benini:2017dus}, which we usually keep implicit in our discussion. This quotient reflects the fact that a unit monopole operator is dressed with~$k_\text{bare}$ fermion zero modes, thanks to the Chern-Simons term.} a magnetic zero-form symmetry~$U(1)_m$ with current~$j_m^\mu = {1 \over 4\pi} \ep^{\mu\nu\rho} f_{\nu\rho}$, and a charge-conjugation symmetry~$\CC$. By contrast, time reversal~$\CT$ sends~$k \to -k$ and is therefore only a symmetry when $k = 0$. When~$k \neq 0$, no symmetry forbids a flavor-singlet fermion mass~$m$, which is indeed generated by loops, so that we must tune~$m$ to reach the massless point.\footnote{~This notion is well defined in suitably weakly-coupled regimes. At strong coupling, there may be many massless points, or phase transitions, unrelated by any symmetry, as we dial~$m$.}  

As in~\cite{Dumitrescu:2025vfp}, we replace~$a \to A + a$, where~$A$ is a background magnetic field, with~$F_{xy} = B > 0$, and~$a$ is the fluctuating photon. In isolation, such a magnetic field breaks~$\CC$ and~$\CT$, but not~$\CC\CT$; the latter therefore maps the theory with level~$k$ to the theory with level~$-k$ in the same $B$-field (i.e.~it is not a symmetry unless~$k = 0$). Every Dirac flavor~$\Psi^i$ is now quantized into Landau levels of energy~$E = \pm \sqrt{2Bn}$, with~$n \geq 0$ and~$B/2\pi$ states per unit area. We will refer to the modes in the lowest Landau level, corresponding to~$n = 0$, as zero modes. Below we will take~$N_f, k$ fixed and focus on strong magnetic fields~$B \gg e^4$.

\subsection{The Gauss Law and the Vanishing Photon Mass}\label{mcssecgauss}\label{mcssechall}

Varying~\eqref{mcsaction} with respect to~$a_0$ gives the total charge density~$j^0_\Psi + {k_\text{bare} \over 2\pi} \left( B + f_{xy} \right)$, where~$j_\Psi^0$ is the contribution from the fermions. Integrating over space, we obtain Gauss' law, which takes the form of a filling constraint for the fermions,
\be\label{mcsgauss}
\int d^2 x\,  j_\Psi^0  = \nu_\text{tot} \, {B (\text{Area})\over 2\pi}~, \qquad \nu_\text{tot} = - k_\text{bare} = {N_f \over 2} - k~.
\ee
Here the charge density~$j^0_\Psi$ of the fermions is normalized as in~\cite{Dumitrescu:2025vfp}: it vanishes when the negative-energy levels of the Dirac sea are filled and the zero modes in the lowest Landau level are empty, so that exactly~$\nu_\text{tot}$ further states must be filled per flux quantum. 

Let us begin by neglecting the effects of the Coulomb interaction (to be taken into account below), and treat the fermions as free. Then~\eqref{mcsgauss} leads to the following possible filling patterns for the Landau levels:
\begin{itemize}
    \item[(i)] If~$|k| < N_f/2$, then the lowest Landau level contains~$L = N_f/2 - k$ fermions per flux quantum, with~$0 < L < N_f$, while all higher Landau levels are empty. 
    \item[(ii)] If~$k = - N_f (n + \half)$ with~$n \geq 0$, then all Landau levels~$0, 1, \ldots, n$ are completely filled, for all flavors and flux quanta. 
    \item[(iii)] If~$k = - N_f (n - \half) - L$ with~$n \geq 1$ and~$0 < L < N_f$, then the lower Landau levels~$0,1, \ldots, n-1$ are completely filled, while the top level, with index~$n$, only contains~$L$ fermions per flux quantum. 
\end{itemize}
Values~$k \geq N_f/2$ are related to these by~$\CC\CT$; in particular, all zero modes are empty if $k = N_f/2$.

In case~(ii) the ground state of the free fermions is unique. By contrast, in cases~(i) and~(iii) the partially filled level is highly degenerate, and it is the interactions that determine how its fermions are distributed over the flavors and the orbitals. This in turn determines their backreaction on the photon propagator. 

A useful simplification occurs in situations in which there is an electromagnetic charge gap.\footnote{~See~\cite{Dumitrescu:2024jko} for a recent discussion of charge gaps in QED$_3$ without a magnetic field.} This is clearly the case for fully filled Landau levels, i.e.~case (ii) above, but as we will see in section~\ref{mcsseczero} it also holds in case (i), where we partially fill the lowest Landau level. Whenever there is a charge gap, the physical, effective Chern-Simons level~$k_\text{eff}(0)$ in the deep IR is completely fixed by the Gauss law~\eqref{mcsgauss}, as we explain below~\eqref{mcsSzero}, and hence it cannot depend on the dimensionless coupling~$e^2/ \sqrt{B}$.   It can therefore be computed at one loop, by treating the fermions as non-interacting -- once their filling pattern has been determined by the interactions. 
In addition, we will see that the vacuum (e.g.~on a spatial torus) is unique up to an~$SU(N_f)$ rotation; therefore the effective Chern-Simons level should be properly quantized.

More precisely,  let~$k_\text{eff}(p)$ be the running Chern-Simons level in the presence of the magnetic field, defined as in equation~(D.24) of~\cite{Dumitrescu:2025vfp} via the parity-odd part of the static two-point function of the current~$j^\mu$ that couples to~$a_\mu$, at spatial momentum~$p$. At large momenta~$p \gg \sqrt B$ the magnetic field is unimportant, and~$k_\text{eff}(p)$ approaches the UV Chern-Simons level~$k$ in~\eqref{kphys} of the massless theory without a magnetic field, see the discussion around equation~(D.28) of~\cite{Dumitrescu:2025vfp}. We are interested in the value~$k_\text{eff}(0)$ at long distances, which determines whether the photon acquires a Chern-Simons mass.

As we will see, the charge-gapped ground states that we will find in cases~(i) and~(ii) are very simple: a given fermion flavor~$\Psi^i$ has all of its modes in a given Landau level~$n \geq 0$ either completely filled or completely empty, and we denote by~$n_i$ the highest level filled in this way by~$\Psi^i$.\footnote{~If it fills no Landau level, we take~$n_i = -1$.} For such states, the one-loop calculation for~$k_\text{eff}(0)$ proceeds as follows: there is a contribution from~$k_\text{bare}$ in~\eqref{mcsaction}; empty modes in the lowest Landau level do not contribute; and for each flavor, every completely filled Landau level contributes~$+1$ (see section~2.5.2 and appendix~D.3.2 of~\cite{Dumitrescu:2025vfp} and~\cite{Nguyen:2016itg}). We find
\be\label{mcsSzero}
k_\text{eff}(0) = k_\text{bare} + \sum_{i = 1}^{N_f} \big( n_i + 1 \big) = k + \sum_{i = 1}^{N_f} \Big( n_i + \half \Big) = 0~,
\ee
since the sum over~$n_i + 1$ is the number~$\nu_\text{tot} = - k_\text{bare}$ of filled states per flux quantum.\footnote{~The special case~$k = 0$ was explained below equation~(3.16) of~\cite{Dumitrescu:2025vfp}, while the~$N_f = 1$ theory without a Maxwell term was analyzed in~\cite{Cuomo:2021qws} using~\cite{Nguyen:2016itg}.} Thus the Hall response of the filled Landau levels exactly cancels the Chern-Simons term at long distances. This phenomenon is well known: for non-relativistic fermions it underlies anyon superconductivity~\cite{Chen:1989xs,Fetter:1989fu}, and for Dirac fermions it was discussed in~\cite{Hosotani:1993dg,Hosotani:1994sc,Itoh:1995zr,Itoh:1998xk,Itoh:1998pi}.
This cancellation of the level was to be expected in a theory with a gap and a dynamical gauge field, in a translation invariant state. If it had not canceled, then the IR theory, which contains just the $U(1)$ gauge field, would not obey the Gauss law in the presence of the magnetic field.

The vanishing of~$k_\text{eff}(0)$ has important consequences:
\begin{itemize}
    \item The photon is massless; as in~\cite{Dumitrescu:2025vfp}, it is the Nambu-Goldstone boson of the magnetic~$U(1)_m$ zero-form symmetry. 

    \item In fact, the photon is also (simultaneously, see e.g.~\cite{Hosotani:1994vx,Watanabe:2013iia,Alberte:2020eil}) the NGB of the Lorentz boosts that are spontaneously broken by the magnetic field,\footnote{~We disagree with the claim in~\cite{Hosotani:1993dg,Hosotani:1994sc} that a magnetic field is generated spontaneously. Suppose that the energy density~$\CE(B)$ of the ground state had its minimum at~$B_0 \neq 0$. Varying the area at fixed magnetic flux gives the pressure~$p = B \, \CE'(B) - \CE(B)$, which equals~$- \CE$ at~$B_0$. The stress tensor is then proportional to~$\eta^{\mu\nu}$, so that a boost preserves the energy density, but it induces an electric field~$\langle \vec E \rangle \neq 0$. A constant shift of~$\vec E$ is a unitary transformation that commutes with the Gauss law and only affects the Maxwell term in the Hamiltonian. Removing~$\langle \vec E \rangle$ in this way lowers the energy density by~$\langle \vec E \rangle^2 / 2 e^2$, below its assumed minimum.} which is dynamical in QED$_3$.
    \item The Chern-Simons term does not modify the Coulomb potential~$e^2/p^2$ at long distances, so that charges are logarithmically confined.
\end{itemize}
These statements apply in cases~(i) and~(ii), where the ground state is flavor-polarized and can be determined reliably. We do not know if they also hold in case~(iii): there the flavor-polarized state is unstable, and we have not determined whether the true ground state has a charge gap, or even whether it preserves translations and rotations.

\subsection{Case (i): Partially Filled Lowest Landau Level}\label{mcsseczero}

We now turn to case~(i) of section~\ref{mcssecgauss}, in which the lowest Landau level contains~$L = N_f/2 - k$ fermions per flux quantum, with~$0 < L < N_f$. We proceed as in section~3 of~\cite{Dumitrescu:2025vfp}, where~$N_f = 2$ and~$L = 1$. 

At energies below the energy~$\sqrt{2B}$ of the first Landau level, we project onto the lowest Landau level. As in~\cite{Dumitrescu:2025vfp}, we denote the Landau-gauge annihilation operators of the zero modes by~$\psi^i_q$, where~$q \in \R$ is the momentum in the~$y$-direction, and the state annihilated by all~$\psi^i_q$ by~$|0\rangle$. They satisfy~$\{\psi^i_q, (\psi^j_{q'})^\dagger\} = 2\pi \delta(q - q') \, \delta^{ij}$. At leading order the zero modes carry no spatial current, and only the charge density in~\eqref{mcsgauss} survives. As in equation~(3.15) of~\cite{Dumitrescu:2025vfp}, it is given in momentum space by
\be\label{mcsjzero}
j^0(\vec p \,) = F_p \int {dq \, dq' \over (2\pi)^2} \; 2\pi \delta(q - q' - p_y) \, e^{- i p_x (q + q')/(2B)} \; (\psi^i_{q'})^\dagger \psi^i_q - L \, {B \over 2\pi} \, (2\pi)^2 \delta^{(2)}(\vec p \,)~.
\ee
Here~$F_p = e^{- \vec p^{\, 2}/(4B)}$ is the form factor of the lowest Landau level, the repeated flavor index~$i$ is summed, and the second term is the background charge density~$k_\text{bare} B / 2\pi$ due to the Chern-Simons term. The charge density~$j^0(\vec p \,)$ carries momentum~$- \vec p$, and~$j^0(\vec p \,)^\dagger = j^0(- \vec p \,)$. It is also useful to strip off the form factor~$F_p$ and the background charge, and to define the density~$\b \rho(\vec p \,)$ of the guiding centers through~$j^0(\vec p \,) = F_p \, \b \rho(\vec p \,) - L \, {B \over 2\pi} \, (2\pi)^2 \delta^{(2)}(\vec p \,)$.

\paragraph{Integrating out the photon.} As in section~3.3 of~\cite{Dumitrescu:2025vfp}, we consider the theory at a Wilsonian energy scale~$\Lambda$ with
\be\label{mcswilson}
e^2 \ll \Lambda \ll \sqrt B~.
\ee
The lower limit ensures that the theory is weakly coupled, and the upper limit that the remaining degrees of freedom are the fermion zero modes and the photons with energies below~$\Lambda$. The leading interaction between the zero modes is generated by the tree-level exchange of a photon with momentum or energy above~$\Lambda$. Since the photon only couples to the charge density~\eqref{mcsjzero} at this order, it is convenient to use Coulomb gauge, in which the exchange of~$a_0$ is instantaneous. This leads to the following term in the effective Hamiltonian at the scale~$\Lambda$,
\be\label{mcsHzero}
H_C = {e^2 \over 2} \int_{|\vec p \,| > \Lambda} {d^2 p \over (2\pi)^2} \, \big[ j^0(\vec p \,) \big]^\dagger \, {1 \over \vec p^{\, 2}} \; j^0(\vec p \,)~,
\ee
which generalizes equation~(3.20) in~\cite{Dumitrescu:2025vfp}. Two comments are in order:
\begin{itemize}
    \item The photons with momenta below~$\Lambda$ remain weakly coupled as we lower~$\Lambda$, see the discussion around equation~(4.8) in~\cite{Dumitrescu:2025vfp}. At leading order in~$e^2/\sqrt B$ we can therefore extend the integral in~\eqref{mcsHzero} to all momenta, and the contribution from~$\vec p = 0$ then imposes the Gauss law~\eqref{mcsgauss}.
    \item When~$k \neq 0$, the Chern-Simons term mixes~$a_0$ with~$f_{xy}$ through~$k_\text{eff}(p)$. This modifies the Coulomb potential~$e^2/\vec p^{\, 2}$ in~\eqref{mcsHzero} at relative order~$k^2 e^4/B$, which we neglect here.
\end{itemize}

\paragraph{Finding the ground states.} As in~\cite{Dumitrescu:2025vfp}, the Hamiltonian~\eqref{mcsHzero} is a sum of positive terms. A state~$|\chi\rangle$ therefore has zero energy, and is a ground state, if and only if
\be\label{mcscond}
j^0(\vec p \,) |\chi\rangle = 0 \qquad \text{for} \quad |\vec p \,| > \Lambda~.
\ee
These conditions imply the same conditions for all non-zero momenta. The reason is that the densities of the guiding centers, $\b \rho(\vec p \,) = j^0(\vec p \,)/F_p$ for~$\vec p \neq 0$ (see below~\eqref{mcsjzero}), satisfy the algebra~\cite{Girvin:1986zz,Ezawa:2002nn}
\be\label{mcsgmp}
\big[ \b \rho(\vec p \,), \b \rho(\vec p^{\,\prime}) \big] = 2 i \sin \left( {\vec p \wedge \vec p^{\,\prime} \over 2B} \right) \b \rho(\vec p + \vec p^{\,\prime})~, \qquad \vec p \wedge \vec p^{\,\prime} = p_x p'_y - p_y p'_x~,
\ee
and every momentum is the sum of two momenta above~$\Lambda$ that are not collinear. The ground states are therefore the same for every value of~$\Lambda$, and more generally for every potential that is non-negative everywhere, and strictly positive in some window of momenta. Fourier transforming~\eqref{mcscond} over~$p_x$ at fixed~$p_y$, as in equation~(3.25) of~\cite{Dumitrescu:2025vfp}, and using the Gauss law at~$\vec p = 0$, we obtain 
\be\label{mcsorbital}
(\psi^i_{q'})^\dagger \psi^i_q \, |\chi\rangle = L \, \delta_{q q'} \, |\chi\rangle \qquad \text{for all} \quad q, q'~.
\ee
Here, and in the argument that follows, we imagine discretizing~$q$ and~$q'$, e.g.~by compactifying the spatial directions on a large torus.

Let us first set~$q = q'$ in~\eqref{mcsorbital}. This condition requires that every orbital is occupied by exactly~$L$ fermions; up to an~$SU(N_f)$ rotation, we take these to be the first~$L$~flavors, with indices~$i= 1, \ldots, L$. Now consider~\eqref{mcsorbital} for two different orbitals~$q$ and~$q'$, and suppose that the orbital~$q$ is occupied by the first~$L$ flavors. The constraint states that no fermion can hop from one orbital to the other. If the orbital~$q'$ were occupied by a different set of~$L$ flavors, it would contain a fermion of one of the other~$N_f - L$ flavors, which could hop into~$q$. Thus every orbital is occupied by the same~$L$ flavors, and we obtain the state
\be\label{mcsvacua}
|L\rangle = \prod_{q} \, \prod_{i = 1}^{L} (\psi^i_q)^\dagger \, |0\rangle~.
\ee
For~$N_f = 2$, $L = 1$ it reduces to the state in equation~(3.24) of~\cite{Dumitrescu:2025vfp}, up to a flavor rotation. A global~$SU(N_f)$ rotation of~\eqref{mcsvacua} chooses a different set of~$L$ occupied flavors, the same at every orbital, and hence gives another ground state.

\paragraph{Symmetry breaking.} In infinite volume, the ground states are labeled by the~$L$-dimensional subspace of occupied flavors. They are therefore parametrized by a Grassmannian,
\be\label{mcsSSB}
{\rm Gr}(L, N_f) = SU(N_f) / S\big( U(L) \times U(N_f - L) \big)~, \qquad L = {N_f \over 2} - k~,
\ee
and the flavor symmetry is spontaneously broken to~$S\big( U(L) \times U(N_f - L) \big)$. This generalizes the discussion of~$k = 0$ in section~4.1 of~\cite{Dumitrescu:2025vfp}. These states are flavor-polarized in the sense of section~\ref{mcssecgauss}, so that~\eqref{mcsSzero} applies: the photon is massless, and the magnetic symmetry~$U(1)_m$ is spontaneously broken as well. 

As in~\cite{Dumitrescu:2025vfp}, the breaking of~$U(1)_m$ is intertwined with that of the flavor symmetry, so that a combination of the two remains unbroken. To see this, note that the state~\eqref{mcsvacua} with~$N_\phi$ flux quanta has~$U(1)_m$ charge~$N_\phi$, and that a block-diagonal flavor rotation~$\text{diag}(U_L, U_{N_f - L})$ in~$S\big(U(L) \times U(N_f - L)\big)$ multiplies it by the phase~$(\det U_L)^{N_\phi}$, because the first~$L$ flavors are occupied in every orbital. The state is therefore invariant if the flavor rotation is accompanied by the~$U(1)_m$ rotation with phase~$(\det U_L)^{-1} = \det U_{N_f - L}$. Taking into account the global form of the symmetry group, the full symmetry breaking pattern is
\be\label{mcsunbroken}
{SU(N_f) \times U(1)_m \over \Z_{N_f}} \quad \longrightarrow \quad {S\big( U(L) \times U(N_f - L) \big) \over \Z_{N_f}}~,
\ee
where the unbroken subgroup consists of the elements~$\big( \text{diag}(U_L, U_{N_f - L}) \, , \, \det U_{N_f - L} \big)$. In particular, the unbroken~$U(1)$ symmetry is generated by~$T_f - L (N_f - L) \, Q_m$. Here~$Q_m$ is the~$U(1)_m$ charge and~$T_f = \text{diag}\big( (N_f - L) \, {\bf 1}_L \, , \, - L \, {\bf 1}_{N_f - L} \big)$ generates the flavor rotations that commute with~$SU(L) \times SU(N_f - L)$, so that this is the combination whose charge density vanishes in the state~\eqref{mcsvacua}. For~$N_f = 2$ and~$L = 1$ we recover equation~(3.34) in~\cite{Dumitrescu:2025vfp}, where the second flavor is occupied. As explained there, the order parameter is the minimal monopole operator; it is gauge invariant once it is dressed with~$L$ zero modes of different flavors, and it therefore carries~$L$ antisymmetrized flavor indices. The space of vacua associated with~\eqref{mcsunbroken} is a circle bundle over the Grassmannian~\eqref{mcsSSB}, 
\be\label{mcsvacman}
\CV = {U(N_f) \over SU(L) \times U(N_f - L)} = {SU(N_f) \over SU(L) \times SU(N_f - L)}~, \qquad S^1 \to \CV \to {\rm Gr}(L, N_f)~,
\ee
whose fiber is the orbit of~$U(1)_m$.\footnote{~To understand the second form of~\eqref{mcsvacman}, note that the unbroken subgroup in~\eqref{mcsunbroken} is defined by the map~$\text{diag}(U_L, U_{N_f - L}) \mapsto \det U_{N_f - L}$ from~$S\big( U(L) \times U(N_f - L) \big)$ to~$U(1)_m$. This map is onto, and its kernel is~$SU(L) \times SU(N_f - L)$, because~$\det U_L \, \det U_{N_f - L} = 1$. The first statement means that every~$U(1)_m$ rotation of a vacuum can be undone by a flavor rotation, so that~$SU(N_f)$ alone acts transitively on~$\CV$; the second identifies the flavor rotations that leave a vacuum invariant without a compensating~$U(1)_m$ rotation. Thus~$U(1)_m$ cancels against the~$U(1)$ factor of the unbroken subgroup, with no discrete remnant.} The second form is manifestly symmetric under the exchange~$L \leftrightarrow N_f - L$ of occupied and empty flavors, i.e.~under~$k \to -k$, as required by~$\CC\CT$.

The fact that the space of vacua is the circle bundle~\eqref{mcsvacman}, rather than the Grassmannian~\eqref{mcsSSB}, is tied to the vanishing of the Chern-Simons level~$k_\text{eff}(0)$ in~\eqref{mcsSzero}, and it is needed for consistency with the translation symmetry of the theory. To explain this, recall that in a background magnetic field~$B$ for a global~$U(1)$ symmetry with charge~$Q$ the momenta do not commute, $[P_x, P_y] = - i B \, Q$, which can be viewed as an anomaly in the continuous translation symmetry~\cite{Seiberg:2024wgj,Seiberg:2024yig}. In QED$_3$ the magnetic field is not a background field. It is the charge density of the magnetic symmetry~$U(1)_m$, and~$Q$ is the gauge charge, which vanishes on all physical states by the Gauss law, together with the fact that all charges are logarithmically confined (thanks to the massless photon). The translations therefore commute, as they do in any state with a non-zero density of an ordinary global charge. Now consider a sigma model whose target space is the Grassmannian~\eqref{mcsSSB}. As we will see around~\eqref{mcssigma} below, the magnetic field leads to a term with one time derivative in its action, and as a result its momenta do not commute,
\be\label{mcstrans}
\big[ P_x, P_y \big] = i \, {B \over 2\pi} \int d^2 x \, \big( \d_x \CA_y - \d_y \CA_x \big)~.
\ee
Here~$\CA$ is the connection in~\eqref{mcssigma}, and the integral is~$2\pi$ times the skyrmion number, so that the right-hand side does not vanish on skyrmions. Such a sigma model can therefore not be the complete low-energy theory of QED$_3$. Instead, the photon is massless, and it couples to the skyrmion current of the Grassmannian. Since there is no Chern-Simons term for the photon, the Gauss law of the low-energy theory sets the total skyrmion number to zero, so that the right-hand side of~\eqref{mcstrans} vanishes and the translations commute. Equivalently, the massless photon supplies the~$S^1$ fiber in~\eqref{mcsvacman}; unlike the Grassmannian, the total space~$\CV$ has no non-contractible two-spheres, and hence there are no skyrmions. This should be contrasted with QCD$_3$ in section~\ref{qcdsec}, where the magnetic field is a background field for the baryon symmetry. There the translations are anomalous, the target space is the Grassmannian, and the non-commuting momenta of its skyrmions, which are the baryons, are precisely what is needed to match the anomaly, see~\eqref{MagTrans} and~\eqref{SigTrans}.

\paragraph{Some simple excitations.} Acting on~$|L\rangle$ with a single~$(\psi^i_q)^\dagger$ or~$\psi^j_q$ gives a charged state, which is logarithmically confined. The lightest excitations are therefore neutral particle-hole pairs, in which a fermion is moved from an occupied flavor~$j \leq L$ to an empty flavor~$i > L$. As in equation~(3.43) of~\cite{Dumitrescu:2025vfp}, the pair has a definite momentum~$\vec K$,\footnote{~We denote the momentum of the pair by~$\vec K$, rather than by~$\vec k$ as in~\cite{Dumitrescu:2025vfp}, to avoid confusion with the Chern-Simons level~$k$.}
\be\label{mcspair}
|ij; \vec K \rangle = \sqrt{2\pi \over B} \int {dq \, dq' \over (2\pi)^2} \; 2\pi \delta(q - q' + K_y) \, e^{i K_x (q + q')/(2B)} \; (\psi^i_{q'})^\dagger \psi^j_q \, |L\rangle~.
\ee
These states have norm~$(2\pi)^2 \delta^{(2)}(\vec K - \vec K')$. The particle and the hole carry a fundamental index of~$SU(N_f - L)$ and an antifundamental index of~$SU(L)$, respectively, so that there are~$L (N_f - L)$ such flavor waves. Since~$j^0(\vec p \,)$ is a flavor singlet that annihilates~$|L\rangle$, we find from~\eqref{mcsjzero} that
\be\label{mcsjonpair}
j^0(\vec p \,) \, |ij; \vec K \rangle = 2 i F_p \sin \left( {\vec K \wedge \vec p \over 2B} \right) |ij; \vec K - \vec p \, \rangle~,
\ee
exactly as in equation~(3.45) of~\cite{Dumitrescu:2025vfp}. Acting again with~$j^0(- \vec p \,)$, we conclude that~\eqref{mcspair} is an exact eigenstate of the Hamiltonian~\eqref{mcsHzero}, with energy
\be\label{mcsomega}
\omega(K) = e^2 \int {d^2 p \over (2\pi)^2} \, {F_p^2 \over \vec p^{\, 2}} \left[ 1 - \cos \left( {\vec K \wedge \vec p \over B} \right) \right] = {e^2 \over 4\pi} \, \Big[ \log x + \gamma_E + \Gamma(0, x) \Big]~, \qquad x = {K^2 \over 2B}~.
\ee
This is the dispersion relation in equation~(3.47) of~\cite{Dumitrescu:2025vfp}. It does not depend on~$N_f$, $L$ or~$k$. 

At small momenta~$K \ll \sqrt B$ we find
\be\label{mcsalpha}
\omega(K) = \alpha K^2 \, \left( 1 - {K^2 \over 8B} + \cdots \right)~, \qquad \alpha = {e^2 \over 8 \pi B}~.
\ee
The flavor waves are thus the expected Nambu-Goldstone bosons of the symmetry breaking described around~\eqref{mcsSSB}, with the quadratic dispersion relation of a ferromagnet. As in~\cite{Dumitrescu:2025vfp}, the stiffness~$\alpha$ is dominated by photon momenta of order~$\sqrt B$. At large momenta~$K \gg \sqrt B$ the energy grows logarithmically, $\omega(K) = {e^2 \over 2\pi} \log (K/\sqrt B \,) + \CO(e^2)$, which is the two-dimensional Coulomb energy of a particle and a hole that are separated by the distance~$d = K/B$. 

\paragraph{The low-energy sigma model.} The degrees of freedom at low energies are the flavor waves and the photon. We describe the former by the projector~$P = Z Z^\dagger$ onto the~$L$-dimensional subspace of occupied flavors. Here~$Z$ is an~$N_f \times L$ matrix that satisfies~$Z^\dagger Z = {\bf 1}_L$, and that is defined up to~$Z \to Z \, U_L$. Generalizing sections~3.7 and~4.3.3 of~\cite{Dumitrescu:2025vfp}, the effective action at leading order in derivatives is
\be\label{mcssigma}
\begin{split}
S = \; & \int dt \, d^2 x \, \left[ {B \over 2\pi} \, \tr \big( Z^\dagger i \d_t Z \big) - {e^2 \over 32 \pi^2} \, \tr \big( \d_a P \, \d_a P \big) - {1 \over 4 e^2} f_{\mu\nu} f^{\mu\nu}\right] - {1 \over 2\pi} \int a \wedge d \CA + \cdots~, \\
& \CA = - i \tr \big( Z^\dagger d Z \big)~.
\end{split}
\ee
The first term sums the Berry phases of the occupied flavors over the~$B/2\pi$ orbitals per unit area, and the coefficient of the second term is fixed by the dispersion relation~\eqref{mcsalpha}. As in equation~(3.70) of~\cite{Dumitrescu:2025vfp}, the first term is part of the mixed Chern-Simons term~$- {1 \over 2\pi} \int d (A + a) \wedge \CA$ for the total gauge field, which also contains the last term in~\eqref{mcssigma}. Note that the level~$k$ only enters~\eqref{mcssigma} through~$L = N_f/2 - k$. 

The last term in~\eqref{mcssigma} couples the photon to the flavor waves, with the same consequences as in~\cite{Dumitrescu:2025vfp}. First, the electric current is the topological current~$j^\mu = - {1 \over 2\pi} \, \ep^{\mu\nu\rho} \d_\nu \CA_\rho$ of the Grassmannian, so that skyrmions are electrically charged and hence logarithmically confined. Second, if we dualize the photon to a compact scalar, then this scalar is fibered over the Grassmannian with connection~$\CA$, and it parametrizes the~$S^1$ fiber of the space of vacua~\eqref{mcsvacman}. The resulting sigma model with target space~$\CV$ takes the form of equation~(4.18) in~\cite{Dumitrescu:2025vfp}, and for~$N_f = 2$, $L = 1$ it reduces to the model on a squashed three-sphere in equation~(3.78) there. The ellipsis in~\eqref{mcssigma} includes topological terms that are needed to match the 't Hooft anomalies, which we do not determine here.

Finally, we briefly comment on the corrections to the results of this subsection. At fixed~$N_f$ and~$k$ they are suppressed by powers of~$e^2/\sqrt B$: they arise from the mixing of Landau levels, from the screening of the photon by the fermions in the other Landau levels (at relative order~$N_f e^2/\sqrt B$, see equation~(4.11) of~\cite{Dumitrescu:2025vfp}), and from the Chern-Simons term, which enters through~$k_\text{eff}(p)^2$ (at relative order~$k^2 e^4/B$). As in~\cite{Dumitrescu:2025vfp}, our analysis is therefore controlled if~$B \gg (N_f e^2)^2$. The last two effects preserve the positivity of the potential in~\eqref{mcsHzero}, on which the conclusions above rely.

\subsection{Case (ii): Completely Filled Landau Levels}\label{mcssecfilled}

In case~(ii) all flavors fill the zero modes and, if~$n \geq 1$, the Landau levels~$1, \ldots, n$. The ground state of the free fermions is now unique and gapped, so that it is not modified at leading order: the flavor symmetry is unbroken, and by~\eqref{mcsSzero} the photon is massless. A fermion in level~$n+1$, or a hole in level~$n$, is charged and hence logarithmically confined. The lightest excitations of the fermions are therefore neutral particle-hole pairs of energy~$\Delta = \sqrt{2B} \, (\sqrt{n+1} - \sqrt n \,)$, up to corrections of order~$e^2$. At lower energies only the photon remains, and at large~$B \gg e^4$ it is described by the Maxwell term in~\eqref{mcsaction}.

\subsection{Case (iii): Partially Filled Higher Landau Levels}\label{mcssecpartial}

Finally, we turn to case~(iii), in which the levels~$0, \ldots, n-1$ are completely filled, while the level~$n \geq 1$ contains~$L$ fermions per flux quantum, with~$0 < L < N_f$. At leading order the filled lower levels are inert, and we need the interaction between the fermions in level~$n$. It is natural to expect that the  ground states are again flavor-polarized, but as we will now explain, this is not the case. Unlike the zero modes in the LLL, the fermions in a higher Landau level carry a spatial current, which changes their interaction qualitatively.

\paragraph{The charge density and the current.} Let~$P_n$ be the projector onto the level~$E = \sqrt{2Bn}$, and let~$\psi^i_q$ now denote the operator that annihilates a fermion of flavor~$i$ in the orbital~$q$ of this level. In appendix~\ref{mcsapp} we use the wave functions of the level to show that the projections of the charge density~$j^0 = \Psi^\dagger_i \Psi^i$ and of the spatial current~$j^a = - \b \Psi_i \gamma^a \Psi^i$ are
\be\label{mcsvertices}
\begin{split}
& P_n \, j^0(\vec p \,) \, P_n = F_n(p) \, \b \rho(\vec p \,)~, \qquad\;\; P_n \, j^a(\vec p \,) \, P_n = - i \ep^{ab} p_b \, \mu_n(p) \, \b \rho(\vec p \,)~, \\
& F_n(p) = e^{-s/2} \, {L^{(0)}_n(s) + L^{(0)}_{n-1}(s) \over 2}~, \qquad \mu_n(p) = e^{-s/2} \, {L^{(1)}_{n-1}(s) \over \sqrt{2 B n}}~, \qquad s = {\vec p^{\, 2} \over 2B}~.
\end{split}
\ee
Here~$\ep^{xy} = 1$, the~$L^{(\alpha)}_n(s)$ are Laguerre polynomials (not to be confused with the filling~$L$), and~$\b \rho(\vec p \,)$ is the density of the guiding centers, defined as below~\eqref{mcsjzero} in terms of the~$\psi^i_q$ of the level~$n$; it satisfies the same algebra~\eqref{mcsgmp}. For the zero modes, $F_0(p) = F_p$ is the form factor in~\eqref{mcsjzero} and~$\mu_0 = 0$. The current in~\eqref{mcsvertices} is a magnetization current, $j^a = \ep^{ab} \d_b \mathfrak m$ with~$\mathfrak m = - \mu_n \b \rho$, which couples to the photon through~$\int d^2 x \, \mathfrak m \, f_{xy}$. At long wavelengths, every fermion in level~$n$ therefore carries the magnetic moment~$- \mu_n(0) = - \d E_n / \d B$.

\paragraph{Integrating out the photon.} We now integrate out the photon at order~$e^2$, in Coulomb gauge. The exchange of~$a_0$ is instantaneous and gives the Coulomb interaction without any approximation, while a transverse photon with energy transfer~$\omega$ couples to the transverse current~$j_T$,
\be\label{mcsexch}
{e^2 \over 2} \int {d^2 p \over (2\pi)^2} \, \left[ {j^0(-\vec p \,) \, j^0(\vec p \,) \over \vec p^{\, 2}} - {j_T(-\vec p \,) \, j_T(\vec p \,) \over \vec p^{\, 2} - \omega^2} \right]~,
\ee
where transverse current is defined by
\be\label{mcsjT}
j_T(\vec p \,) = {i \, \ep^{ab} \, p_a \, j_b(\vec p \,) \over |\vec p \,|} = |\vec p \,| \, \mathfrak m(\vec p \,)~.
\ee
Here the second equality holds for a magnetization current~$j^a = \ep^{ab} \d_b \mathfrak m$, such as the one in~\eqref{mcsvertices}. It satisfies~$j_T(- \vec p \,) = j_T(\vec p \,)^\dagger$, so that the second term in~\eqref{mcsexch} is attractive when~$\omega = 0$.
For fermions that remain in level~$n$, $\omega$ vanishes at leading order; since the interactions lead to~$\omega \sim e^2$, while~$p \sim \sqrt B$, retardation enters at relative order~$e^4/B$. Finally, if a fermion makes a virtual transition to another level, then~$\omega \sim \sqrt B$ and the exchange is not static, but at order~$e^2$ such processes only contribute to the energies of single fermions, which are constant on a Landau level and the same for all flavors. We conclude that the fermions in level~$n$ interact through
\be\label{mcsVn}
H_n = \half \int {d^2 p \over (2\pi)^2} \, V_n(p) : \! \b \rho(- \vec p \,) \, \b \rho(\vec p \,) \! :~, \qquad V_n(p) = e^2 \left[ {F_n(p)^2 \over \vec p^{\, 2}} - \mu_n(p)^2 \right]~.
\ee
Here~$\b \rho$, defined in \nref{mcsvertices},  excludes the uniform density, which is cancelled by the background charge as in~\eqref{mcsjzero}. The first term in~$V_n$ is the Coulomb repulsion. The second term is due to the exchange of the magnetic field between the magnetic moments: integrating out~$f_{xy}$ in~$\int d^2 x \, \big( f_{xy}^2/2e^2 - \mathfrak m f_{xy} \big)$ gives~$- \half e^2 \, \mathfrak m^2$. It is attractive, and at long wavelengths it combines with the first correction to the Coulomb term into the contact interaction~$-3 n e^2/2B$. Hence~$V_n$ is not positive, e.g.~$V_1 < 0$ if~$1.04 \sqrt B < p < 3.86 \sqrt B$. Unlike~\eqref{mcsHzero}, the Hamiltonian~\eqref{mcsVn} is therefore not a sum of positive terms, and the argument that led to~\eqref{mcsvacua} fails.

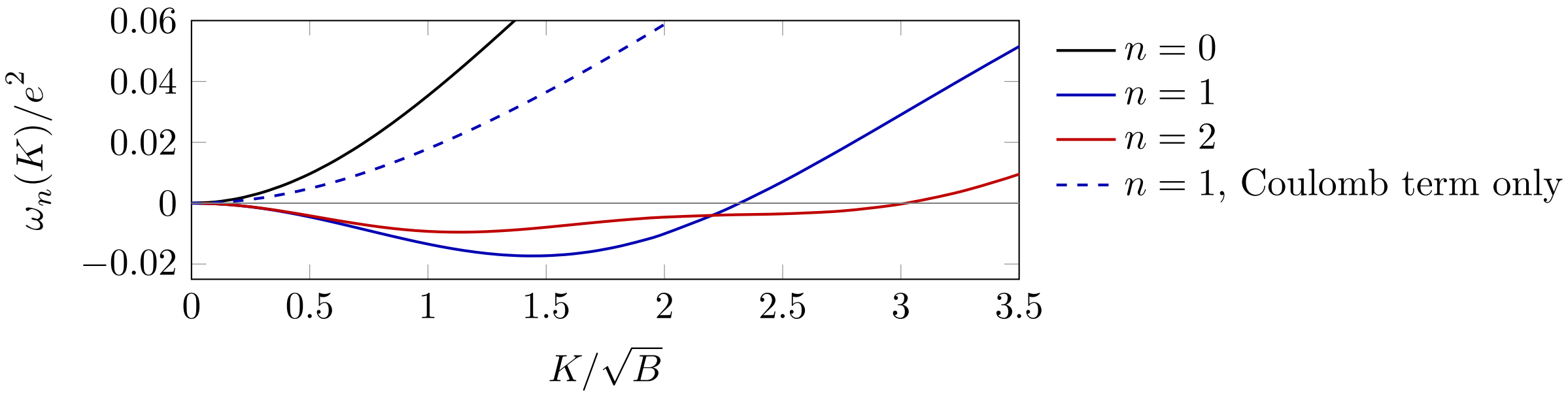
\begin{figure}[t]
\centering
\begin{tikzpicture}
\begin{axis}[width=0.6\textwidth, height=4.2cm, xmin=0, xmax=3.5, ymin=-0.025, ymax=0.06, xlabel={$K/\sqrt B$}, ylabel={$\omega_n(K)/e^2$}, scaled y ticks=false, ytick={-0.02,0,0.02,0.04,0.06}, yticklabels={$-0.02$,$0$,$0.02$,$0.04$,$0.06$}, legend pos=outer north east, legend cell align=left, legend style={draw=none, font=\small}, tick label style={font=\small}, label style={font=\small}]
\addplot[black, thick, smooth] coordinates {(0,0) (0.10,0.00040) (0.20,0.00158) (0.30,0.00354) (0.40,0.00624) (0.50,0.00964) (0.60,0.01370) (0.70,0.01836) (0.80,0.02356) (0.90,0.02924) (1.00,0.03532) (1.10,0.04174) (1.20,0.04843) (1.30,0.05533) (1.40,0.06238) (1.50,0.06952) (1.60,0.07670) (1.70,0.08387) (1.80,0.09099) (1.90,0.09804) (2.00,0.10498) (2.25,0.12174) (2.50,0.13749) (2.75,0.15217) (3.00,0.16579) (3.25,0.17843) (3.50,0.19018) (3.75,0.20115) (4.00,0.21141) (4.25,0.22106) (4.50,0.23016) (4.75,0.23876) (5.00,0.24692)};
\addlegendentry{$n = 0$}
\addplot[blue!70!black, thick, smooth] coordinates {(0,0) (0.10,-0.00020) (0.20,-0.00078) (0.30,-0.00173) (0.40,-0.00300) (0.50,-0.00452) (0.60,-0.00624) (0.70,-0.00808) (0.80,-0.00995) (0.90,-0.01176) (1.00,-0.01344) (1.10,-0.01490) (1.20,-0.01607) (1.30,-0.01689) (1.40,-0.01730) (1.50,-0.01726) (1.60,-0.01676) (1.70,-0.01579) (1.80,-0.01433) (1.90,-0.01241) (2.00,-0.01005) (2.25,-0.00243) (2.50,0.00708) (2.75,0.01780) (3.00,0.02907) (3.25,0.04041) (3.50,0.05149) (3.75,0.06213) (4.00,0.07225) (4.25,0.08184) (4.50,0.09091) (4.75,0.09950) (5.00,0.10767)};
\addlegendentry{$n = 1$}
\addplot[red!75!black, thick, smooth] coordinates {(0,0) (0.10,-0.00020) (0.20,-0.00077) (0.30,-0.00167) (0.40,-0.00282) (0.50,-0.00412) (0.60,-0.00546) (0.70,-0.00672) (0.80,-0.00783) (0.90,-0.00869) (1.00,-0.00926) (1.10,-0.00951) (1.20,-0.00946) (1.30,-0.00913) (1.40,-0.00860) (1.50,-0.00791) (1.60,-0.00715) (1.70,-0.00639) (1.80,-0.00568) (1.90,-0.00507) (2.00,-0.00459) (2.25,-0.00389) (2.50,-0.00350) (2.75,-0.00256) (3.00,-0.00028) (3.25,0.00375) (3.50,0.00952) (3.75,0.01667) (4.00,0.02470) (4.25,0.03313) (4.50,0.04163) (4.75,0.04995) (5.00,0.05800)};
\addlegendentry{$n = 2$}
\addplot[blue!70!black, thick, dashed, smooth] coordinates {(0,0) (0.10,0.00020) (0.20,0.00079) (0.30,0.00177) (0.40,0.00312) (0.50,0.00483) (0.60,0.00686) (0.70,0.00921) (0.80,0.01184) (0.90,0.01474) (1.00,0.01787) (1.10,0.02122) (1.20,0.02477) (1.30,0.02851) (1.40,0.03241) (1.50,0.03648) (1.60,0.04069) (1.70,0.04503) (1.80,0.04950) (1.90,0.05408) (2.00,0.05876) (2.25,0.07081) (2.50,0.08316) (2.75,0.09556) (3.00,0.10776) (3.25,0.11958) (3.50,0.13090) (3.75,0.14164) (4.00,0.15180) (4.25,0.16141) (4.50,0.17048) (4.75,0.17908) (5.00,0.18724)};
\addlegendentry{$n = 1$, Coulomb term only}
\addplot[gray, thin, forget plot] coordinates {(0,0) (3.5,0)};
\end{axis}
\end{tikzpicture}
\caption{Energy~$\omega_n(K)$ of a flavor wave above the flavor-polarized state of level~$n$, from~\eqref{mcsomega} and~\eqref{mcsclosed}.}
\label{mcsfigomega}
\end{figure}

\paragraph{Instability of the flavor-polarized state.} It is nevertheless instructive to examine the analogue of~\eqref{mcsvacua}, i.e.~the flavor-polarized state~$|L\rangle_n$ in which the level~$n$ is filled for the first~$L$ flavors and empty for the others. It is annihilated by~$\b \rho(\vec p \,)$ for~$\vec p \neq 0$, and hence it is an exact eigenstate of~$H_n$. As in section~\ref{mcsseczero}, the particle-hole states~\eqref{mcspair}, now built on~$|L\rangle_n$, are exact eigenstates as well. By the algebra that led to~\eqref{mcsomega}, their energy relative to~$|L\rangle_n$ is
\be\label{mcsomegan}
\begin{split}
& \omega_n(K) = \int {d^2 p \over (2\pi)^2} \, V_n(p) \left[ 1 - \cos \left( {\vec K \wedge \vec p \over B} \right) \right] = \alpha_n K^2 + \CO(K^4)~, \\
& \alpha_n = {e^2 \over 8 \pi B} \int_0^\infty ds \, \left[ F_n^2 - {s \, e^{-s} \over n} \big( L^{(1)}_{n-1}(s) \big)^2 \right] = {e^2 \over 8\pi B} \left( \half - 1 \right) = - {e^2 \over 16 \pi B}~,
\end{split}
\ee
while the energies of single fermions cancel. The stiffness~$\alpha_n$ is negative. It does not depend on~$n$, for reasons that we explain at the end of appendix~\ref{mcsapp}. In terms of the dispersion relation~$\omega(K)$ of the zero modes in~\eqref{mcsomega}, we find
\be\label{mcsclosed}
\begin{split}
\omega_1(K) & =  \omega(K)  + {e^2 \over 4 \pi} \left[- {7 \over 4} + \Big( {7 \over 4} + {x \over 4} \Big) e^{-x} \right]~, \\
 \omega_2(K)  & = \omega(K) + { e^2 \over 4 \pi } \left[ - {19 \over 8} + \Big( {19 \over 8} + {7 x \over 8} + {11 x^2 \over 16} + {x^3 \over 16} \Big) e^{-x}\right]~, \qquad x = {K^2 \over 2B}~.
\end{split}
\ee
which are plotted in  figure~\ref{mcsfigomega}. 

We conclude that, at leading order in~$e^2/\sqrt B$, the flavor-polarized state of a partially filled level~$n \geq 1$ is unstable: it is neither a local minimum of the energy nor the ground state of~$H_n$.  Here~\eqref{mcsVn} is the complete two-body interaction at order~$e^2$. Its corrections arise from the mixing of~$a_0$ with~$f_{xy}$ through~$k_\text{eff}(p)$, which couples the charge density to the magnetic moments, from the screening of the photon, and from the mixing of Landau levels. We have not computed them, but they are suppressed by powers of~$e^2/\sqrt B$, and we expect that they do not change the sign of~$\alpha_n$ if the magnetic field is sufficiently strong.

\paragraph{Semiclassical picture of the attraction.}  The attraction between the magnetic moments in~\eqref{mcsVn}, which causes the instability, has a simple semiclassical interpretation. Since the fermions are massless, they move at the speed of light~$c = 1$, whatever their energy. A fermion in the level~$n \geq 1$ therefore circles on an orbit whose radius is set by its energy,
\be\label{mcsorbit}
R_c = {E_n \over B} = \sqrt{2n \over B}~,
\ee
and which encloses~$n$ flux quanta. Since it completes the orbit in the time~$2\pi R_c$, it constitutes a loop of current~$1/2\pi R_c$, whose magnetic moment -- the current times the area of the loop -- has magnitude~$R_c/2 = \sqrt{n/2B}$. This is exactly~$\mu_n(0) = \d E_n/\d B$.   All fermions in the level circulate in the same sense, and parallel currents attract. In~$2+1$ dimensions the magnetic field of a current loop is confined to its interior, where~$f_{xy} = e^2 \, \mathfrak m$, so that two orbits only interact when they overlap. Equivalently, every orbit lowers the magnetic field in its interior, so that other fermions would lower their energies by sitting there. 

The fact that the fermions are relativistic is essential. For a charge of velocity~$v$ the magnetic moment of the orbit is~$v R_c/2$, so the attraction is suppressed by~$v^2$ relative to the Coulomb repulsion. This is why it is negligible for non-relativistic electrons in a magnetic field, e.g.~in the quantum Hall effect. Here~$v = 1$, and at long wavelengths the ratio of the two terms in~$V_n$ is~$\vec p^{\, 2} \mu_n(0)^2 = (p R_c)^2/4$. The attraction thus competes with the repulsion when~$p \sim 1/R_c$, i.e.~once the orbits overlap, which is where~$V_n$ becomes negative. In contrast, zero modes have vanishing energy for every~$B$: they carry no current, so that~$\mu_0 = 0$, and their interaction~\eqref{mcsHzero} only contains the Coulomb repulsion. The semiclassical picture is only qualitative when~$n$ is small, even though it reproduces the magnetic moment exactly.

\paragraph{The ground state.} We do not know the ground state of~$H_n$. Exact diagonalization for~$N_f = 2$, $L = 1$ and~$n = 1, 2$ on tori with up to~$14$ flux quanta gives flavor-singlet ground states, but these systems are too small to determine the correct phase in infinite volume. It is possible that translations are spontaneously broken, as for non-relativistic electrons in partially filled higher Landau levels~\cite{Koulakov:1996zz,Moessner:1996zz}. This is also suggested by figure~\ref{mcsfigomega}: the energy of a flavor wave is most negative at a non-zero momentum of order~$\sqrt B$, so that the flavor-polarized state is most unstable towards a modulation whose wavelength is of order the magnetic length.

\section{QCD$_3$ in a Magnetic Field}\label{qcdsec}

\subsection{Lagrangian, Symmetries, and the Baryon Magnetic Field}
  
We now consider $SU(N_c)$ QCD$_3$ with an even number $N_f$ of massless two-component Dirac fermions in the fundamental representation. We choose the parity-preserving theory at zero field, with the counterterm that cancels the color parity anomaly~\cite{Redlich:1983kn,Dumitrescu:2025vfp}. We also use the parity-symmetric contact term for the background baryon field. The theory has an $SU(N_f)$ flavor symmetry and a $U(1)_b$ baryon symmetry under which each quark has charge $+1$. In particular, a color-singlet baryon made of $N_c$ quarks has charge $N_c$.

We turn on a background connection $A^{(b)}_\mu$ for the $U(1)_b$ baryon global symmetry, with uniform magnetic field $B=F^{(b)}_{xy}>0$, where $F^{(b)}=dA^{(b)}$. At fixed $N_c$ and $N_f$, we consider the regime
\be \la{Smallg}
 g^2\ll\sqrt B~.
\ee
For the color connection $A_\mu=A_\mu^aT^a$ we take $F_{\mu\nu}=\partial_\mu A_\nu-\partial_\nu A_\mu-i[A_\mu,A_\nu]$. Our conventions are
\[
 \tr(T^aT^b)=\tfrac12\delta^{ab}~,\qquad [T^a,T^b]=if^{abc}T^c~,\qquad
 {\cal L}_{\rm YM}=-{1\over2g^2}\tr(F_{\mu\nu}F^{\mu\nu})~.
\]

\subsection{Zero-Energy States of the Leading Interaction}

At energies lower than the energy of the first Landau level,   $\sqrt{2B}$,  we project onto the lowest Landau level (LLL). At leading order only the time component of the quark color current survives. As in  (3.15) of~\cite{Dumitrescu:2025vfp} we find the current in momentum space 
\begin{equation}\la{CurrentExp}
 J^{0a}(\vec p)=F_p\int {dq\,dq'\over(2\pi)^2}\,2\pi\delta(q-q'-p_y)\,
 e^{-ip_x(q+q')/(2B)}\,(\psi^i_{q'})^\dagger T^a\psi^i_q~,
 \qquad F_p=e^{-\vec p^{\,2}/(4B)}~.
\end{equation}
Here $\psi^i_q$ is a column of annihilation operators in color space, the repeated flavor $i$ is summed, and $\{\psi^{i\alpha}_q,(\psi^{j\beta}_{q'})^\dagger\}=2\pi\delta(q-q')\delta^{ij}\delta^{\alpha\beta}$. 
The current $J^{0a}(\vec p)$ carries momentum $-\vec p$ and $J^{0a}(\vec p)^\dagger=J^{0a}(-\vec p)$.  

\paragraph{Integrating out the high energy gluons.}

We will now consider the theory at Wilsonian {\it energy} scale $\Lambda $ with 
\be \la{WilRG}
g^2 \ll \Lambda \ll \sqrt{B} 
\ee 
The lower limit ensures that the theory is weakly coupled.  Note that we are organizing the renormalization group by energy scales, not momentum scales, because the fermions are very localized but have low energies.  In this regime the low energy degrees of freedom are the gluons and the lowest Landau level. There are interactions among the fermions that are generated by integrating out the gluons  with momenta or energies higher than $\Lambda $. The leading effect comes from the tree level gluon exchange among the fermions that involves the coupling of the gluon to the leading order expression for the fermion current \nref{CurrentExp}. 
Since this current involves only the time component, we can use a Coulomb gauge where the propagator for the gluon is local in time or instantaneous. 
This means that integrating out such gluons leads to the following term in the effective Hamiltonian at scale $\Lambda $
\be \la{4ptHam}
V_4 =  {g^2 \over 2}  \int_{|p| > \Lambda }   { d^2 p \over (2 \pi)^2 }  \left[J^{0a}({\vec p } ) \right]^\dagger { 1 \over p^2 } J^{0a}({\vec p })  
 \ee

\paragraph{Finding the ground state of the four fermion Hamiltonian.}

        An interesting feature of \nref{4ptHam} is that it is a sum of positive terms. Therefore if we want to minimize this Hamiltonian we should impose 
        \be \la{currCons}
        J^{0a}(\vec p)|\chi \rangle  =0  ~~~~~{\rm for } ~~~ |p| > \Lambda
        \ee 
        We now compute the commutator of two such currents with collinear momenta. We can do it directly or use the algebra in   \cite{Girvin:1986zz,Ezawa:2002nn} to find   
        \be 
        \left[J^{0 a}  (\vec p) , J^{0b} ({{\vec p} \, }' ) \right] = i f^{ab }_{~c} \exp \left(   { \vec p . {{\vec  p} \, }' \over 2 B }  \right) J^{0c} (\vec p + {{\vec  p} \, }' ) ~,~~~~~~~ {\rm with} ~~~~~~\vec p \, \parallel \, \vec p'
        \ee 
        This means that \nref{currCons} for $|p|>\Lambda $ also implies \nref{currCons} for all momenta since the sum of two large momenta in opposite directions could give a small momentum. 

      We can Fourier transform the condition \nref{currCons}, with the current \nref{CurrentExp}, over $p_x$ at fixed $p_y$ to obtain

\be \la{ColConst}
  (\psi^{i   }_{q'} )^\dagger T^a  \psi^{i   }_q  |\chi \rangle =0 ~~~~~{\rm for ~all } ~~~q\,, \, q' , \, a~.
\ee 
  In the argument that follows, we imagine discretizing $q$ and $q'$, but we will not say it explicitly. This can be achieved by compactifying the spatial dimensions on a large $T^2$. 

Let us first consider a single orbital, setting $q=q'$ in \nref{ColConst}. This condition means that we should consider a color singlet combination. For orientation, let us discuss first the particular case of $N_c= N_f =2$.\footnote{~For~$N_c = 2$ the fundamental representation is pseudoreal, and without a magnetic field the~$U(N_f)$ flavor symmetry is enhanced to~$Sp(N_f)$, in conventions where~$Sp(1) = SU(2)$, see for instance~\cite{Komargodski:2017keh}. Since~$U(1)_b$ is a subgroup of~$Sp(N_f)$, the baryon magnetic field explicitly breaks~$Sp(N_f) \to U(N_f)$. The symmetries are then the same as for~$N_c > 2$, and the discussion below applies without change. A remnant of the enhanced symmetry is visible on a single orbital: the operators~$b^{ij}_q$ in \nref{Oneq} and their adjoints commute with the color charges of that orbital, and together with the flavor rotations they generate~$Sp(2)$, under which the five states in \nref{Oneq} form the vector representation of~$Sp(2)/\Z_2 = SO(5)$. This is not a symmetry of the constraints \nref{ColConst} that involve different orbitals.} On a single orbital there are five color singlets, up to normalization,
\be \la{Oneq}
 |0\rangle_q~,\qquad b^{ij}_q|0\rangle_q\quad (ij=11,12,22)~,\qquad
 b^{11}_q b^{22}_q|0\rangle_q~ ~,~~~~~~{\rm with} ~~~~b^{ij}_q=\epsilon_{\alpha\beta}(\psi^{i\alpha}_q)^\dagger(\psi^{j\beta}_q)^\dagger
\ee
The middle three states are symmetric in flavor and form a spin-one multiplet. 

Now consider \nref{ColConst} for two different orbitals $q$ and $q'$. If we take $q$ to be empty, any quark at $q'$ could move into it. The constraint therefore requires $q'$ to be empty as well. Similarly, if $q$ is full, any hole at $q'$ would allow a quark to move from $q$ to $q'$. Thus all orbitals must be full in this case.

For the middle case, choose $b_q^{11}|0\rangle_q$ at orbital $q$, so both colors of flavor 1 are occupied and flavor 2 is empty. A hole of flavor 1 at $q'$ would allow a quark to move from $q$ to $q'$. A quark of flavor 2 at $q'$ could move in the opposite direction. The constraint in both directions therefore requires $q'$ to have the same filling as $q$. Since $q'$ was arbitrary, we obtain the three representatives
\be \la{StatesLow}
 |0\rangle~,\qquad \prod_q b_q^{11}|0\rangle~,\qquad
 \prod_q(b_q^{11} b_q^{22})|0\rangle~,
\ee
where $|0\rangle$ is the empty LLL. A global $SU(2)_f$ rotation of the middle state chooses the same occupied flavor at every orbital and hence gives another ground state.

\paragraph{General $N_c$ and $N_f$.}
For general $N_c$ and $N_f$, suppose that at one orbital we fill all $N_c$ colors of the first $L$ flavors and leave the other flavors empty. A hole in any of the first $L$ flavors at another orbital would allow a quark to hop out of the chosen orbital. A quark in any of the other $N_f-L$ flavors could hop into it. Thus every orbital has the same $L$ filled flavors. Writing $\mathcal B^\dagger_{i,q}$ for the operator that fills flavor $i$ at $q$, we obtain the representatives
\be \la{VacuaL}
 |L\rangle=\prod_q\prod_{i=1}^L {\cal B}^\dagger_{i,q}|0\rangle~,\qquad
 {\cal B}^\dagger_{i,q}={1\over N_c!}\epsilon_{\alpha_1\ldots\alpha_{N_c}}
 (\psi_q^{i\alpha_1})^\dagger\cdots(\psi_q^{i\alpha_{N_c}})^\dagger~.
\ee
Here $L=0,\ldots,N_f$. A filled flavor at one orbital is a color singlet, and Pauli exclusion blocks hopping between orbitals, so all these states obey \nref{ColConst}. There are no other solutions (up to flavor rotations). 
The vacua are then parametrized by 
\be \la{Grassm}
 {\rm Gr}(L,N_f)=SU(N_f)/S\big(U(L)\times U(N_f-L)\big)~.
\ee
Every state~$|L\rangle$ is an eigenstate of baryon number, so that~$U(1)_b$ is not spontaneously broken, with no NGB. In particular at $N_f=2$, $L=1$ the unbroken continuous symmetries include both the flavor Cartan and baryon number, up to discrete center identifications.

We have been discussing the problem of finding the ground state of the Hamiltonian~\nref{4ptHam}.\footnote{~Similar comments apply to the discussion around~\eqref{mcsHzero}.} This Hamiltonian has a characteristic energy scale $g^2$. However, our Wilsonian energy cutoff~\nref{WilRG} is at a higher scale; so we could wonder why we minimize this Hamiltonian, since it involves an energy scale smaller than the cutoff $\Lambda$. 
In order to answer this question we should note that there is a large number of fermion modes within a cell of size $\Lambda^{-1}$, which is the region probed by a gluon at the cutoff scale. More precisely, we have 
  $B/(2\pi\Lambda^2)$ orbitals per color and flavor in a cell of area $\Lambda^{-2}$. The assignment of a typical interaction energy of order $g^2$ per orbital would tell us that the typical state of the fermions has an energy of order~$g^2 B \Lambda^{-2} $. 
  If this energy were much larger than $\Lambda$, this would mean that the Wilsonian cutoff is indeed selecting a lower energy subspace of the fermions. For this purpose, we choose  $\Lambda $ in the parametric window
\be \la{NewLamCo}
 g^2\ll\Lambda\ll(g^2B)^{1/3}\ll\sqrt B~,
\ee
which implies that $g^2 B \Lambda^{-2} \gg \Lambda $, meaning that the Wilsonian logic forces us to look at the low energy subspace of \nref{4ptHam}.  This is achieved by first looking at the ground state and then adding a relatively small number of excitations. 

\subsection{Induced Chern-Simons Terms and the Soft Gluons}

In the Chern--Simons conventions of~\cite{Dumitrescu:2025vfp}, a positive Dirac mass fills its zero modes at $B>0$ and contributes $+1/2$ to the color level, while an empty flavor contributes $-1/2$. We use the fundamental trace for the color Chern--Simons action and $k_b(4\pi)^{-1}\int A^{(b)}dA^{(b)}$ for baryon number. The induced levels on an $L$-branch are therefore
\be \la{YMCSt}
 k_c=L-{N_f\over2}~,\qquad ~~~~~~~~
 k_b=N_c\left(L-{N_f\over2}\right)~.
\ee
Counting quarks relative to half filling gives 
\be 
\langle j_b^0\rangle=N_c(L-N_f/2){ B\over(2\pi)} =k_b { B \over (2\pi)} ,
\ee 
  Both levels \nref{YMCSt} vanish at $L=N_f/2$. The magnetic field preserves $\CC\CT$, which exchanges filled and empty flavors. 
  A flavor rotation relates the two half-filled representatives. The states with $L= N_f/2$ are therefore invariant under~$\CC\CT$ combined with a flavor rotation.

\paragraph{Including the gluons.}
As we lower the cutoff to order $g^2$, the remaining gluons become strongly coupled (we are keeping $N_c$ and $N_f$ fixed). The states \nref{VacuaL} have the special property that the color density, projected on the lowest Landau level, annihilates them at every momentum. To see the consequence, expand about a fixed rank $L$. The leading constrained Hamiltonian takes the form
\be \la{HamOur}
 H^{(L)}=E_{\rm match}^{(L)}+H_{\rm YM-CS}^{(L)}+V_4
   -\int_{|\vec p|<\Lambda}{d^2p\over(2\pi)^2}\,
                   A_0^a(-\vec p)J^{0a}(\vec p)+\cdots~.
\ee
Here $H_{\rm YM-CS}^{(L)}$ contains the soft color fields at level $k_c$ in \nref{YMCSt}, including the gauge-field part of Gauss's law. 
$E_{\rm match}^{(L)}$ allows for an $L$-dependent matching constant. For a physical eigenstate $|\chi_{\rm YM-CS}\rangle$ of the color Hamiltonian, the product
\be \la{EigPro}
 |\chi_{\rm YM-CS}\rangle\otimes|L\rangle
\ee
is an eigenstate of the displayed terms because both $V_4$ and the coupling to $J^{0a}$ vanish on it. The omitted interactions correct both the factorization and the energies, but only by amounts suppressed by the small coupling $g^2/\sqrt{B}$. The energies also depend on the soft gluon dynamics.   

For $L = N_f/2$, $k_c=0$, and the pure color sector confines and supports glueballs, as seen in lattice measurements of its string tension and spectrum~\cite{Teper:1998te}. For $k_c\ne0$, the expected low-energy color sector is the $SU(N_c)_{k_c}$ Chern--Simons theory in the Yang--Mills level convention. Expanding the Yang--Mills--Chern--Simons action to quadratic order gives the tree topological mass $m_{\rm CS}=g^2|k_c|/(4\pi)$~\cite{Deser:1982vy}. However,  at fixed small level we expect a gluonic gap of order $g^2$ with a nonperturbative coefficient. For $ 0 < L < N_f$ we  also have gapless flavor excitations.

\subsection{Lifting the Degeneracy and Finding the Lowest-Energy State}

To find the lowest energy state, we can apply the Vafa-Witten argument \cite{Vafa:1984xh}, which concludes that the state with $L = N_f/2$, which preserves~$\CC\CT$ up to a flavor rotation, is the lowest energy state. This is confirmed by an explicit computation discussed below. 

The idea is the following. Let us imagine adding a mass term which is $m>0$ for the first $r$ flavors and negative, $-m$,  for the last $N_f-r$ flavors. This mass term explicitly breaks the flavor symmetry to $U(1) \times SU(r) \times SU(N_f -r)$. We will compare the full fermion determinants in these various cases.
For each flavor the determinant has the form 
\be 
  D_m = \det  \left(  i \!\not \! \partial + \not \! \! A  +  \not \! \! A^{(b)}{\bf 1} + i m \right)  ~, ~~~~~~D_{-m} = D_m^* 
  \ee 
  where we included the color field as well as the external baryon gauge field which is diagonal in color space. 
 The functional integral over the gauge field has the form 
 \be 
  Z_r = \int {\cal D} A  D_m^r D_{-m}^{ N_f -r } = \int {\cal D} A  |D_m|^{N_f} \left( { D_m \over D^*_{m} }\right)^{r - N_f/2} 
  \ee 
The last factor is a pure phase. It is one when $r = N_f/2$. When $r \not = N_f/2$ this phase factor can only make the integral smaller.  Therefore the largest average value is the case $r=N_f/2$,
\be \la{Inequ}
 | Z_{r} | \leq Z_{N_f/2}~,
 \ee 
 which is the minimum energy configuration. Notice that the fermion determinant contains divergences involving $m^2 \Lambda_{UV}$, which are the same for all values of $r$, so that we are comparing UV finite terms with a common subtraction.  
We can now consider the effect of adding the mass $m$ on the various vacua. To leading order in small~$m$ and large~$B$, their energy densities are 
\be 
 { \delta E_{r,L} \over V_2}  = - m { N_c B \over 2 \pi }\left( {N_f\over 2 } - |L -r | \right) + \cdots 
 \ee 
 Assume that, at $m=0$,  the state with $L=N_f/2$ has higher energy than the one with  $L=L_{\rm min}  \not = N_f/2$.  Then turning on  a source with $r=L_{\rm min}$ and an infinitesimal $m$ would lead to a smaller energy  state than a source with $r=N_f/2$, which would violate the inequality \nref{Inequ}.   This means that the state with $L=N_f/2$ should be a ground state. In principle some of the others could be degenerate with this, but we do not expect it from genericity assumptions. 

 \begin{figure}[t]
   \begin{center}
    \includegraphics[scale=.6]{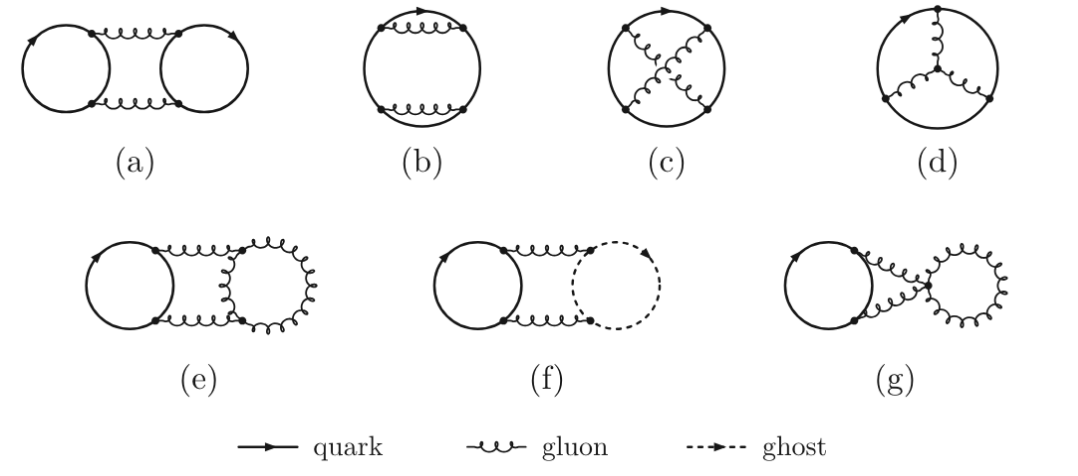}
    \end{center}
    \caption{ (a) The diagram that contributes to \nref{Endif}. (b)-(g) Other three loop diagrams that do not contribute to \nref{Endif} for symmetry reasons, and have not been computed.  }
    \label{3Loop}
\end{figure}

 The prediction from this argument can be confirmed by an explicit computation of the energy of each of the states. On the $L$ vacuum we can compute the full one loop fermion diagram. This corrects the gauge field propagator. Computing then the determinant of this corrected propagator, we find the following expression for the energy density 
 \be \la{Endif}
 { E_{L} - E_{N_f/2} \over V_2 } = \gamma (N_c^2-1) { g^4 \sqrt{B} } \left( L - { N_f \over 2 } \right)^2 ~,~~~~~\gamma = 0.0002044... 
 \ee 
 Explicitly, the polarization tensors of a flavor with filled and with empty zero modes differ only by the Hall term~$(K/2\pi) \, \ep_{\mu\nu\lambda} k^\lambda$, where~$k^\mu = (\omega, \vec p \,)$ is the Euclidean momentum, and
 \be \la{gammaint}
 \begin{split}
 \gamma & = {1 \over 32 \pi^2 \sqrt B} \int {d^3 k \over (2\pi)^3} \, {K(\omega, p)^2 \over \omega^2 + p^2}~, \\
 K(\omega, p) & = \int_0^1 dt \; t^{\, \omega^2/2B} \, \exp\left( - {p^2 (1-t) \over 2B} \right) \\
 & = {1 \over 1 + \omega^2/2B} \; {}_1F_1\big( 1; 2 + \omega^2/2B; - p^2/2B \big)~.
 \end{split}
 \ee
 Here~${}_1F_1$ is Kummer's confluent hypergeometric function. This result comes from the three loop diagram in figure \ref{3Loop}(a). There are other diagrams, see figure \ref{3Loop}(b)-(g), at the same order that do not contribute because they have a single fermion loop and the ${\cal C T}$  symmetry implies that their contribution to \nref{Endif} vanishes. It is interesting to note that this energy density is higher than $g^6$ in the regime \nref{Smallg}, so that we can compute it using perturbation theory and we do not need to understand the non-perturbative dynamics of the gluons (which contribute at order $g^6$ to the energy). 

 A similar structure of vacua was found in~\cite{Armoni:2019lgb} for the theory without a magnetic field, in the limit of large~$N_c$: there are~$N_f + 1$ sectors with different patterns of flavor symmetry breaking, which are degenerate at leading order in~$1/N_c$ and split at the next order, so that most of them are metastable. Here the large magnetic field renders the problem weakly coupled, so that we can establish this structure, and compute the splitting \nref{Endif} explicitly, for any~$N_c$.

\subsection{Flavor Waves, Mesons, and Baryons}

For $0<L<N_f$, we can remove a quark of flavor $j\leq L$ and add one of flavor $i>L$. As in the quantum Hall spin-wave calculation~\cite{Bychkov1981,PhysRevB.30.5655} and (3.42)--(3.46) of~\cite{Dumitrescu:2025vfp}, the neutral particle--hole pair has a definite momentum. For a matrix $M$ in color space write

\begin{align}
 |ij;\vec k;M\rangle={}&\sqrt{{2\pi\over B N_c}}
  \int {dq\,dq'\over(2\pi)^2}\,2\pi\delta(q-q'+k_y)
  e^{ik_x(q+q')/(2B)}
  (\psi^i_{q'})^\dagger M\psi^j_q\,|L\rangle~. \la{TwoPart}
\end{align}

The singlet has $M={\bf 1}$ and norm $(2\pi)^2\delta^{(2)}(\vec k-\vec k')$. We use the same prefactor for $M=T^a$, so the adjoint states have color metric $\tr(T^aT^b)/N_c$ relative to the singlet. The particle and hole carry a fundamental index of $SU(N_f-L)$ and an antifundamental index of $SU(L)$, respectively. Using \nref{CurrentExp} gives
\be
 J^{0a}(\vec p)|ij;\vec k;{\bf 1}\rangle
  =2i F_p\sin\!\left({\vec k\wedge\vec p\over2B}\right)
            |ij;\vec k-\vec p;T^a\rangle~~~~~~{\rm with}
    ~~~~ \vec k\wedge\vec p = k_x p_y - k_y p_x       
\ee
Acting again with $J^{0a}(-\vec p)$ and summing uses $\sum_a T^aT^a=C_F{\bf 1}$, with $C_F=(N_c^2-1)/(2N_c)$. The singlet is an eigenstate of $V_4$ with energy
\be \la{DispRel}
 \omega(k)=g^2 C_F\int_{|\vec p|>\Lambda}{d^2p\over(2\pi)^2}
        {e^{-\vec p^{\,2}/(2B)}\over\vec p^{\,2}}\,
        \left[1-\cos\!\left({\vec k\wedge\vec p\over B}\right)\right]~.
\ee
At this order the hard exchange, with $|p| > \Lambda$,  uses the tree Coulomb kernel. The soft color dynamics must be matched separately. At $k=|\vec k|\ll\sqrt B$, the angular average of the bracket is $k^2p^2/(4B^2)+O(k^4p^4/B^4)$. Therefore
\be \la{Goldst}
 \omega(k)=\alpha k^2\,[1+O(k^2/B)]~,\qquad
 \alpha={g^2 C_F\over8\pi B} ~.
\ee
Here we assumed $\Lambda \ll \sqrt{B}$. 
These are the expected Goldstone bosons, which have a quadratic dispersion relation and multiplicity 
 $L(N_f-L)$. The coefficient $\alpha$ is dominated by gluon momenta of order $\sqrt B$, where perturbation theory applies.

 We now consider larger values of $k$. Formally extending the tree kernel to zero gluon momentum, $p$,  gives the closed expression of~\cite{Dumitrescu:2025vfp}, with the replacement $e^2\to g^2 C_F$,
\be
 \omega_{\rm tree}(k)={g^2 C_F\over4\pi}
      \big[\log x+\gamma_E+\Gamma(0,x)\big]~,\qquad x={k^2\over2B}~.
\ee
For $\sqrt B\ll k\ll B/\Lambda$, the contributing gluon momenta range over $B/k\lesssim p\lesssim\sqrt B$, which gives
\be \la{LogEn}
 \omega(k)={g^2 C_F\over2\pi}\log{k\over\sqrt B}+O(g^2 C_F)~.
\ee
We can view the excitation as a quark anti-quark pair separated by 
a distance
\be \la{DisQQB}
 d={k\over B}~.
\ee
The logarithm is the two-dimensional Coulomb potential at that separation. Lowering the matching scale extends the perturbative window to $k\ll B/g^2$.

\begin{figure}[h]
   \begin{center}
    \includegraphics[scale=.2]{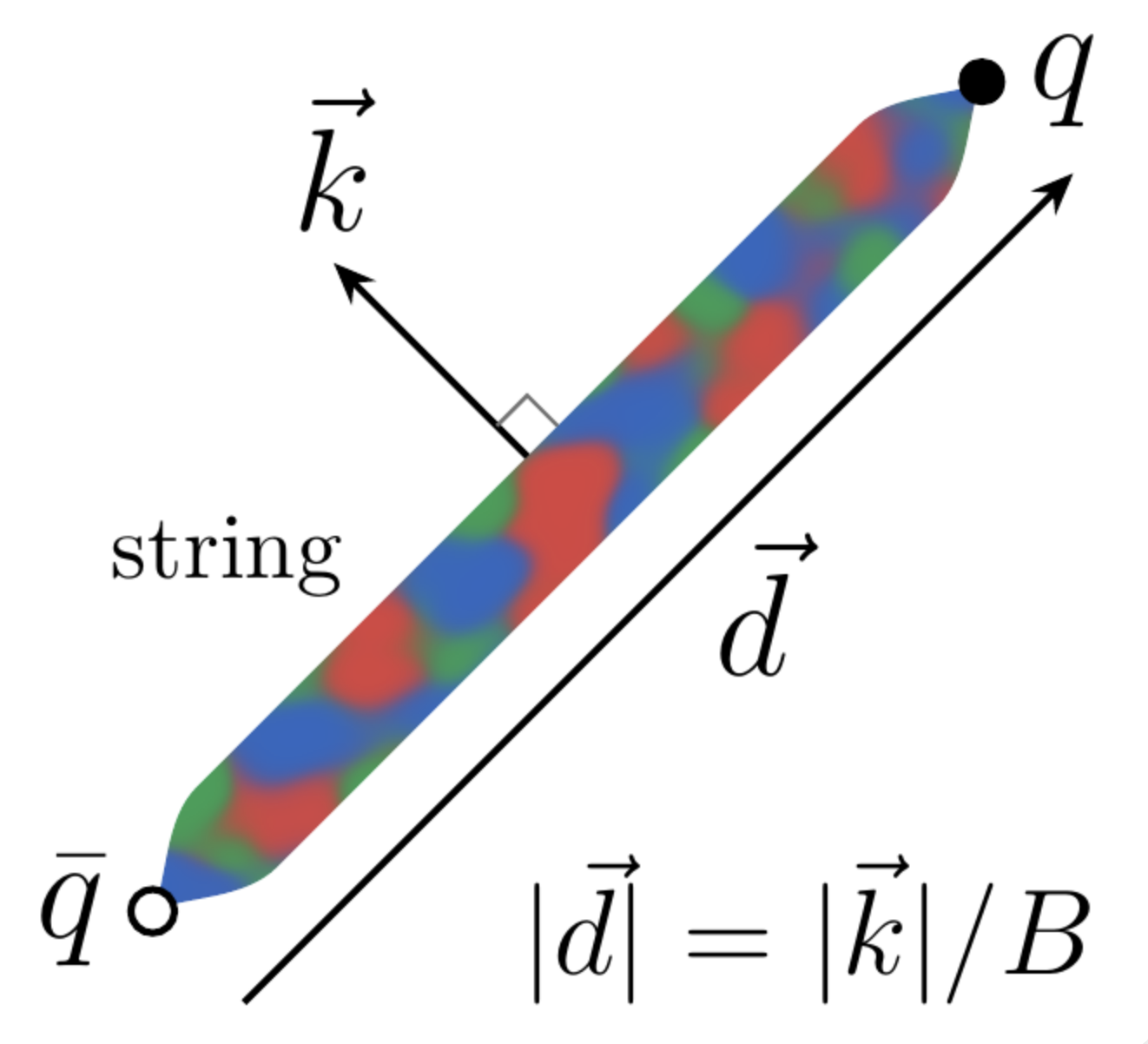}
    \end{center}
    \caption{  For large momentum the quark anti-quark pair is joined by a string.  }
    \label{StringQ}
\end{figure}

For $L = N_f/2$, and  $d\gg 1/g^2$, the pure Yang Mills static potential predicts $\omega \simeq T d$, with string tension $T$ of order $g^4$~\cite{Teper:1998te}, see figure \ref{StringQ}.  In the strict LLL the flavor occupations of this meson allow exactly one particle and one hole.    A neutral glueball cannot decay into two of these flavor waves because the unbroken $U(1)$ in the flavor group assigns the same positive charge to every elementary wave. There are no waves with the opposite charge. This is not a relativistic effective theory, so there is no CRT theorem. However, the string can break by pair creating a baryon anti-baryon pair, including fermions from other Landau levels, which will be energetically favored at sufficiently high distances. Note that a baryon anti-baryon pair can carry momentum if they are well separated.  

When $L \not = N_f/2 $ we have a Chern-Simons term for the gluons, and the quarks and antiquarks are screened at a scale $\mu_{\rm IR} $ of order $g^2$. Then we expect the energy to approach a constant. The logarithm \nref{LogEn} accumulated above that scale contributes ${ g^2 C_F \over 2\pi}\log(\sqrt B/\mu_{\rm IR})$ to the pair energy. The finite contribution is sensitive to soft gluons. The two sources correspond to fundamental and antifundamental Wilson lines in the color Chern--Simons theory.

For $L=0,N_f$ there are no LLL particle--hole mesons. The simplest excitations are baryons.  For $N_c=2$ they contain just two particles. One can check that their energy is positive and the lowest energy is when they are essentially on top of each other, see appendix~\ref{BarEn}.

\subsection{The Grassmannian Sigma Model at Low Energies}
For $0< L< N_f$ the $SU(N_f)$ symmetry is spontaneously broken and we have a space of vacua parametrized by the Grassmannian $\mathrm{Gr}(L,N_f)$ in \nref{Grassm}. 
 A convenient order parameter is the projector $P$ onto the $L$-dimensional subspace of filled flavors, an $N_f \times N_f$ matrix. 
 In order to write the Berry term it is useful to view this matrix as arising from an orthonormal basis $z_1, \cdots , z_L$ and assemble these vectors as the columns of a matrix $Z$. 
   Then $Z^\dagger Z=\mathbf 1_L$ and
$P=ZZ^\dagger$.  
We can then write the low-energy action 
\begin{equation} \la{GraAct}
 S=\int dt\,d^2x\left[
   \frac{N_c B}{2\pi}\,\mathrm{tr}(Z^\dagger i \partial_t Z)
   -\frac{g^2(N_c^2-1)}{64\pi^2}\,
     \mathrm{tr}(\partial_iP\,\partial_iP)
 \right]+\cdots .
\end{equation}
The first term sums the Berry phases of the occupied flavor vectors.
Its coefficient counts the $N_c$ colors and the $B/(2\pi)$ Landau
orbitals per unit area. The second term is the energy cost of varying
the occupied plane in space. Its coefficient follows by matching the low energy dispersion relation \nref{Goldst}. 
  As a side comment, note that at fixed $g^2N_c$, both terms are of order $N_c$ as expected. 

  We can also rewrite the first term in \nref{GraAct} as 
\be \la{Berry}
S_{\rm Berry}  = -{ N_c \over 2\pi } \int F^{(b)} \wedge {\cal A } = -{ N_c \over 2\pi } \int A^{(b) } \wedge d {\cal A } ~~~~~~~~~{\cal A } = - i \tr\left( Z^\dagger d Z\right)~.
\ee 
which shows that topological configurations with~$ { 1 \over 2\pi } \int d {\cal A} = n $ carry baryon number~$-N_c n$. Similar excitations were discussed in \cite{sondhi1993skyrmions,girvin1999quantumhalleffectnovel}. 
Note that in writing \nref{Berry} we used the spatial components of the current which arise as discussed in \cite{Dumitrescu:2025vfp}. 

\paragraph{The Wess-Zumino term.} The terms displayed in \nref{GraAct} are the leading ones at low energies, but they are not the only ones that are fixed by symmetries and anomalies. The most important omission is a Wess-Zumino term, which is already required in the relativistic theory at~$B = 0$. There it has been argued~\cite{Vafa:1983tf,Vafa:1984xh,Vafa:1984xg,Komargodski:2017keh} that for a range of~$N_f$ the massless theory spontaneously breaks~$U(N_f) \to U(N_f/2) \times U(N_f/2)$, so that its Nambu-Goldstone bosons are described by a sigma model with the same target space~${\rm Gr}(N_f/2, N_f)$ as on our~$L = N_f/2$ branch. As emphasized in~\cite{Komargodski:2017keh}, this sigma model must include a Wess-Zumino term with quantized coefficient~$N_c$, in close analogy with four dimensions~\cite{Witten:1983tw,Witten:1983tx}. In the variables used above, it can be written explicitly in terms of the composite~$U(L)$ gauge field~$\widehat \CA$ and its field strength~$\widehat \CF$, with~$L = N_f/2$,
\be \la{CompGauge}
\widehat \CA = - i Z^\dagger d Z~, \qquad \widehat \CF = d \widehat \CA + i \, \widehat \CA \wedge \widehat \CA = - i \, d Z^\dagger \wedge \big( {\bf 1} - P \big) \, d Z~.
\ee
Under~$Z \to Z \, U_L$ they transform as~$\widehat \CA \to U_L^\dagger \, \widehat \CA \, U_L - i \, U_L^\dagger d U_L$ and~$\widehat \CF \to U_L^\dagger \, \widehat \CF \, U_L$, and~$\tr \widehat \CA = {\cal A}$ is the abelian gauge field in \nref{Berry}. If~$N_f \geq 4$, the Wess-Zumino term is a~$\theta$-term for the composite gauge field in four dimensions,
\be \la{WZtheta}
S_{\rm WZ} = {\theta \over 8 \pi^2} \int_{M_4} \tr \big( \widehat \CF \wedge \widehat \CF \big) = - {N_c \over 4\pi} \int_{M_4} \tr \big( P \, dP \wedge dP \wedge dP \wedge dP \big)~, \qquad \theta = 2 \pi N_c~.
\ee
For instance, if we take spacetime to be~$S^3$, and~$M_4$ is a four-dimensional ball whose boundary is that~$S^3$, the fields can be extended to~$M_4$ because~$\pi_3\big( {\rm Gr}(N_f/2, N_f) \big) = 0$ if~$N_f \geq 4$. The second expression in \nref{WZtheta} shows that the Wess-Zumino term only depends on~$P$. Two extensions differ by a map from~$S^4$ to the Grassmannian, for which~${1 \over 8\pi^2} \int \tr \big( \widehat \CF \wedge \widehat \CF \big)$ is an integer; it is~$\pm 1$ on the generator of~$\pi_4\big( {\rm Gr}(N_f/2, N_f) \big) = \Z$. Hence~$e^{i S_{\rm WZ}}$ does not depend on the extension precisely because~$N_c$ is an integer. Note that \nref{WZtheta} involves the non-abelian gauge field: $\tr \big( \widehat \CF \wedge \widehat \CF \big)$ differs from~$d {\cal A} \wedge d {\cal A}$, which is a second, independent four-form that does not appear~\cite{Komargodski:2017keh}. Since~$\tr \big( \widehat \CF \wedge \widehat \CF \big)$ is the exterior derivative of a Chern-Simons form, the Wess-Zumino term can also be written in spacetime, as the Chern-Simons term at level~$N_c$ for the composite gauge field,
\be \la{WZCS}
S_{\rm WZ} = {N_c \over 4\pi} \int \tr \Big( \widehat \CA \wedge d \widehat \CA + {2 i \over 3} \, \widehat \CA \wedge \widehat \CA \wedge \widehat \CA \Big)~,
\ee
which has three derivatives. If~$N_f = 2$ the four-form in \nref{WZtheta} vanishes, and since~$\pi_3(\mathbb{CP}^1) = \Z$ the fields cannot as easily be extended to four dimensions. In that case the Wess-Zumino term is defined by \nref{WZCS}, which reduces to~${N_c \over 4\pi} \int {\cal A} \wedge d {\cal A}$, i.e.~to~$\pi N_c$ times the Hopf invariant; this is the discrete~$\theta$-parameter of the~$\mathbb{CP}^1$ model~\cite{Wilczek:1983cy,Freed:2017rlk}.

The Wess-Zumino term is needed for three reasons. First, the field~$P$ is neutral under~$U(1)_b$, so that baryons can only appear as skyrmions, and the Wess-Zumino term gives them the correct statistics: they are fermions if~$N_c$ is odd. Second, it breaks accidental symmetries of the two-derivative action that are not symmetries of QCD$_3$, e.g.~the exchange~$P \to {\bf 1} - P$ of filled and empty flavors, if it is not combined with time reversal. Third, it is required by anomaly matching. The massless theory has a mixed 't Hooft anomaly between time reversal~$\CT$ and the flavor symmetry~$U(N_f)/\Z_{N_c}$~\cite{Redlich:1983kn,Benini:2017dus,Komargodski:2017keh,Armoni:2019lgb}: in the presence of background gauge fields~$A_f$ for the flavor symmetry, $\CT$ shifts the level of the Chern-Simons counterterm for~$A_f$ by~$N_c$. For even~$N_c$ this shift can be absorbed in a counterterm, unless~$A_f$ has a non-trivial~$\Z_{N_c}$ twist. In the sigma model the antiunitary~$\CT$ acts as~$P \to {\bf 1} - P^T$. The Wess-Zumino term is invariant under this action, but once~$A_f$ is included it shifts by a Chern-Simons term for~$A_f$ at level~$N_c$, as required. Apart from the second point, which is moot because the Berry term in \nref{GraAct} is already odd under~$P \to {\bf 1} - P$, none of this is modified by the magnetic field, which preserves the flavor symmetry and~$\CC\CT$, and the latter also exchanges filled and empty flavors. Hence the same Wess-Zumino term, with coefficient~$N_c$, is present in \nref{GraAct} when~$L = N_f/2$, even though it is subleading in the derivative expansion. On the other branches it is accompanied by the Chern-Simons theory~$SU(N_c)_{k_c}$ with~$k_c$ in \nref{YMCSt}, as in the vacua discussed in~\cite{Armoni:2019lgb}.

\paragraph{The Berry term and translations.} The term with one time derivative in \nref{GraAct} has no analogue at~$B = 0$, but it is also dictated by the relativistic sigma model. There the baryon current is~$N_c$ times the topological current of the Grassmannian, i.e.~a background gauge field~$A^{(b)}$ couples as in the second expression in \nref{Berry}. Evaluating this coupling in the uniform magnetic field~$F^{(b)}_{xy} = B$ gives the first term in \nref{GraAct}.

This term has an important consequence for translations. In the ultraviolet theory, the background field~$A^{(b)}$ is only invariant under translations up to a~$U(1)_b$ gauge transformation, and the conserved momenta therefore do not commute,
\be \la{MagTrans}
\big[ P_x, P_y \big] = - i B \, Q_b~,
\ee
where~$Q_b$ is the baryon number, in units in which a quark has charge one. As emphasized in~\cite{Seiberg:2024wgj,Seiberg:2024yig}, this should be viewed as an anomaly in the continuous translation symmetry (on a spatial torus it explicitly breaks the continuous translations to a discrete subgroup), and like other anomalies it must be reproduced at low energies. In the sigma model this is not automatic, because~$P$ is neutral under~$U(1)_b$: without the Berry term, the translations of~$P$ would commute. The Berry term is precisely what is needed. Since~${\cal A}$ is a connection, rather than a function of~$P$, this term is only well defined up to total derivatives, and consequently the momenta of the sigma model satisfy~\cite{Watanabe:2014pea,Seiberg:2024wgj}
\be \la{SigTrans}
\big[ P_x, P_y \big] = i \, {N_c B \over 2\pi} \int d^2 x \, \big( \d_x {\cal A}_y - \d_y {\cal A}_x \big) = - i B \, Q_b~.
\ee
Here we used the baryon number~$Q_b = - (N_c/2\pi) \int d {\cal A}$ of a skyrmion, which follows from \nref{Berry}. Thus the anomaly \nref{MagTrans} is matched by the Berry term, and a skyrmion moves in the magnetic field like a particle of charge~$Q_b$.

\subsection{Comments on the Large-$N_f$ Case}

At fixed $N_c$ and large $N_f$, we can also take a field small on the scale of the zero-field infrared fixed point, $\sqrt B\ll g^2 N_f$. On the $L = N_f/2 $ branch, the parity-even color polarization is the quark bubble of~\cite{Dumitrescu:2025vfp} with the color trace $\tr(T^aT^b)= {1 \over 2} \delta^{ab}$. At $|\vec p|,|\omega|\ll\sqrt B$, Eqs.~(4.9)--(4.10) in \cite{Dumitrescu:2025vfp} give the leading large-$N_f$ two-derivative color action
\begin{align}
 {\cal L}_{\rm color}^{(2)}
   &={1\over2}K_E(F^a_{0i})^2-{1\over2}K_M(F^a_{xy})^2~,\nonumber\\
 K_E&={1\over g^2}+{N_f  \tilde c\over2 \sqrt B}~,\qquad
 K_M={1\over g^2}+{N_f  \tilde c\over4\sqrt B}~,\qquad
 \tilde c={3\zeta(3/2)\over8\pi^2\sqrt2}~.
\end{align}
The gluon speed in the original time coordinate obeys $v^2=K_M/K_E$. Rescaling time to $t'=vt$ gives the isotropic coupling $g_{\rm eff}^2=(K_EK_M)^{-1/2}$. When the induced kinetic term dominates, $v^2\to 1/2$ and $g_{\rm eff}^2\propto\sqrt B/N_f$. The non-Abelian color dynamics at that lower scale remain to be determined. On a branch with $k_c\ne0$ one must also retain the color Chern--Simons term.

\section*{Acknowledgments}

We would like to thank M.~Metlitski and S.~Pufu for useful discussions. The
work of TD was supported in part by U.S. Department of Energy award DE-SC0009937, as
well as the Simons Collaboration on Global Categorical Symmetries. The work of JM was supported in part by U.S. Department of Energy grant DE-SC0009988. Most of the work on this paper was done by its human authors. However, we have used AI for some computations and to help write the paper.

 \appendix 

\section{Charge Density and Current in a Higher Landau Level}\label{mcsapp}

In this appendix we derive the projections~\eqref{mcsvertices} of the charge density~$j^0 = \Psi^\dagger_i \Psi^i$ and of the spatial current~$j^a = - \b \Psi_i \gamma^a \Psi^i$ onto the Landau level~$E = \sqrt{2Bn}$ with~$n \geq 1$, which we used in section~\ref{mcssecpartial}. 

\paragraph{Wave functions.} We use the Landau gauge~$A_y = B x$ and the gamma matrices~$\gamma^0 = - i \sigma_3$, $\gamma^x = \sigma_1$, $\gamma^y = \sigma_2$ of~\cite{Dumitrescu:2025vfp} (see equations~(2.20) and~(2.4) there). In this background the Dirac equation is~$i \d_t \Psi = h \Psi$, with~$h = i \gamma^0 \gamma^a (\d_a - i A_a)$, and on wave functions proportional to~$e^{i q y}$,
\be\label{mcsdirach}
h = \begin{pmatrix} 0 & \d_x - B \big( x - {q \over B} \big) \\[4pt] - \d_x - B \big( x - {q \over B} \big) & 0 \end{pmatrix}~.
\ee
The entries of~$h$ raise and lower the levels of a harmonic oscillator centered at~$x = q/B$. Let~$\phi_m(x)$, with~$m \geq 0$, be the real, normalized wave functions of this oscillator at~$q = 0$, so that~$\phi_0 = (B/\pi)^{1/4} \, e^{-B x^2/2}$ and
\be\label{mcsladder}
(\d_x - B x) \, \phi_m = - \sqrt{2 B (m+1)} \; \phi_{m+1}~, \qquad (\d_x + B x) \, \phi_m = \sqrt{2 B m} \; \phi_{m-1}~.
\ee
It follows from~\eqref{mcsdirach} and~\eqref{mcsladder} that the wave functions of the level~$E = \sqrt{2Bn}$ with~$n \geq 1$ are
\be\label{mcsunq}
u_{n, q}(\vec x \,) = {1 \over \sqrt 2} \begin{pmatrix} \phi_{n, q}(\vec x \,) \\[2pt] - \phi_{n-1, q}(\vec x \,) \end{pmatrix}~, \qquad \phi_{m, q}(\vec x \,) \equiv e^{i q y} \, \phi_m \Big( x - {q \over B} \Big)~.
\ee
They are normalized as in equation~(2.25) of~\cite{Dumitrescu:2025vfp}, $\int d^2 x \, u^\dagger_{n, q'} u_{n, q} = 2\pi \delta(q - q')$, while the zero modes~$u_q = \phi_{0, q} \, \zeta$ in equation~(2.23) there only have an upper component. On the level~$n$ the Dirac field is~$\Psi^i = \int {dq \over 2\pi} \, u_{n, q} \, \psi^i_q$, as in equation~(2.27) of~\cite{Dumitrescu:2025vfp}, where~$\psi^i_q$ now annihilates a fermion in the state~$u_{n, q}$.

\paragraph{Overlaps.} Every fermion bilinear on the level~$n$ involves overlaps of two such functions with different centers,
\be\label{mcsoverlap}
\int d^2 x \; e^{- i \vec p \cdot \vec x} \; \phi^*_{m, q'}(\vec x \,) \, \phi_{m', q}(\vec x \,) = 2\pi \delta(q - q' - p_y) \; e^{- i p_x (q + q')/(2B)} \; G_{m m'}(\vec p \,)~.
\ee
Here the integral over~$y$ gives the delta function, and the shift~$x \to x + (q + q')/2B$ gives the phase and leaves the function~$G_{m m'}(\vec p \,) = \int dx \, e^{- i p_x x} \, \phi_m(x + p_y/2B) \, \phi_{m'}(x - p_y/2B)$, which does not depend on~$q$ and~$q'$. The delta function and the phase are those in~\eqref{mcsjzero}. Every bilinear is therefore a function of~$\vec p$ multiplied by the density~$\b \rho(\vec p \,)$ of the guiding centers. To compute~$G_{m m'}$, we use the generating function~$\sum_m \phi_m(x) \, z^m/\sqrt{m!} = (B/\pi)^{1/4} \exp \big( {- B x^2/2} + \sqrt{2B} \, z x - z^2/2 \big)$, which turns the integral over~$x$ into a Gaussian integral. With~$p_\pm = p_x \pm i p_y$ and~$s = \vec p^{\, 2}/2B$,
\be\label{mcsgenfun}
\sum_{m, m' \geq 0} G_{m m'}(\vec p \,) \, {z^m \, z'^{\, m'} \over \sqrt{m! \, m'!}} = \exp \left( - {s \over 2} + z z' - {i \over \sqrt{2B}} \, \big( p_+ z + p_- z' \big) \right)~.
\ee
We now expand in~$z$ and~$z'$, using~$p_+ p_- = 2 B s$, and compare with the Laguerre polynomials~$L^{(\alpha)}_n(s) = \sum_{j = 0}^n \binom{n + \alpha}{n - j} \, (-s)^j / j!$. The terms that we need are
\be\label{mcsGmm}
G_{m m}(\vec p \,) = e^{-s/2} \, L^{(0)}_m(s)~, \qquad G_{n, n-1}(\vec p \,) = - {i p_+ \over \sqrt{2 B n}} \; e^{-s/2} \, L^{(1)}_{n-1}(s)~,
\ee
and~$G_{n-1, n}$ is obtained from~$G_{n, n-1}$ by replacing~$p_+ \to p_-$. 

\paragraph{Charge density and current.} The charge density is diagonal in the spinor index, so that~\eqref{mcsunq} and~\eqref{mcsoverlap} give the form factor~$F_n = \half (G_{n n} + G_{n-1, n-1})$ in~\eqref{mcsvertices}. By contrast, the current is off-diagonal: $j^x + i j^y = 2 i \, \Psi^\dagger_i \big( \begin{smallmatrix} 0 & 1 \\ 0 & 0 \end{smallmatrix} \big) \Psi^i$ pairs the upper component of~$u^\dagger_{n, q'}$ with the lower component of~$u_{n, q}$, which gives~$- i \, G_{n, n-1}$, and similarly~$j^x - i j^y$ gives~$i \, G_{n-1, n}$. Together with~\eqref{mcsGmm} this leads to the current in~\eqref{mcsvertices}. We also checked~\eqref{mcsvertices} by integrating the wave functions~\eqref{mcsunq} numerically for~$n \leq 4$. 

\paragraph{The stiffness.} The overlaps~\eqref{mcsoverlap} inherit the orthonormality of the~$\phi_m$,
\be\label{mcsortho}
\int d^2 p \; G^*_{m m'}(\vec p \,) \, G_{l l'}(\vec p \,) = 2 \pi B \, \delta_{m l} \, \delta_{m' l'}~.
\ee
This explains why the stiffness~$\alpha_n$ in~\eqref{mcsomegan} does not depend on~$n$: the charge density is shared equally between the oscillator levels~$n$ and~$n - 1$, which do not interfere and contribute~$1/4 + 1/4$ to the first integral in~\eqref{mcsomegan}, while the current is the single overlap~$G_{n, n-1}$ and contributes~$1$ to the second integral. For the zero modes the first integral equals one and the second is absent, which gives the stiffness~$\alpha$ in~\eqref{mcsalpha}.

 \section{Baryon energy}
\la{BarEn}

Here we consider $N_c=2 $ and we compute the energy of a Baryon state containing two particles built on top of the empty $L=0$ state. 

In order to treat this problem, it is better to consider wavefunctions that diagonalize angular momentum in the plane. Then it is possible to derive the expression for 
\nref{4ptHam} in this basis. These matrix elements involve Laguerre polynomials, $L_n(u)$. It is related to the 
  two-particle pseudopotential construction~\cite{Haldane:1983xm}. In a singlet $T_1^aT_2^a=-C_F$.  For a state of relative angular momentum $n$ the final expression for the energy is 
\begin{align}
 E_{n}&={g^2 C_F\over4\pi}\int_{0}^{\infty}{du\over u}
                  \left[e^{-u/2}-e^{-u} L_n(u)\right]\nonumber\\
        &={g^2 C_F\over4\pi}\big(\log 2+H_n\big)
               ~. \la{QCDbaryon}
\end{align}
Here $H_n=\sum_{s=1}^n1/s$ and $H_0=0$.  The closest pair, $n=0$, has the lowest energy in this tree-level spectrum. Its flavor wavefunction is symmetric. For two orbitals of spin $j$ on the sphere, $n=0$ corresponds to maximal pair angular momentum $2j$.

\newpage

\bibliographystyle{utphys}
\bibliography{GeneralBibliography}

\end{document}